\documentclass[10pt,letterpaper]{article}
\usepackage[margin=0.72in,top=0.77in,bottom=0.74in,headheight=13pt,headsep=12pt]{geometry}
\usepackage{times,amsmath,amssymb,booktabs,graphicx,xcolor,caption,fancyhdr}

\ifdefined\XeTeXversion
\DeclareFontFamily{TU}{ptm}{}
\DeclareFontFamily{TU}{phv}{}
\DeclareFontFamily{TU}{pcr}{}
\DeclareFontShape{TU}{ptm}{m}{n}{<->"[LinLibertine_R.otf]:mapping=tex-text"}{}
\DeclareFontShape{TU}{ptm}{m}{it}{<->"[LinLibertine_RI.otf]:mapping=tex-text"}{}
\DeclareFontShape{TU}{ptm}{b}{n}{<->"[LinLibertine_RB.otf]:mapping=tex-text"}{}
\DeclareFontShape{TU}{ptm}{b}{it}{<->"[LinLibertine_RBI.otf]:mapping=tex-text"}{}
\DeclareFontShape{TU}{ptm}{bx}{n}{<->"[LinLibertine_RB.otf]:mapping=tex-text"}{}
\DeclareFontShape{TU}{ptm}{bx}{it}{<->"[LinLibertine_RBI.otf]:mapping=tex-text"}{}
\DeclareFontShape{TU}{phv}{m}{n}{<->"[LinBiolinum_R.otf]:mapping=tex-text"}{}
\DeclareFontShape{TU}{phv}{m}{it}{<->"[LinBiolinum_RI.otf]:mapping=tex-text"}{}
\DeclareFontShape{TU}{phv}{b}{n}{<->"[LinBiolinum_RB.otf]:mapping=tex-text"}{}
\DeclareFontShape{TU}{phv}{b}{it}{<->"[LinBiolinum_RBO.otf]:mapping=tex-text"}{}
\DeclareFontShape{TU}{phv}{bx}{n}{<->"[LinBiolinum_RB.otf]:mapping=tex-text"}{}
\DeclareFontShape{TU}{phv}{bx}{it}{<->"[LinBiolinum_RBO.otf]:mapping=tex-text"}{}
\DeclareFontShape{TU}{pcr}{m}{n}{<->"[LinLibertine_M.otf]"}{}
\DeclareFontShape{TU}{pcr}{m}{it}{<->"[LinLibertine_MO.otf]"}{}
\DeclareFontShape{TU}{pcr}{b}{n}{<->"[LinLibertine_MB.otf]"}{}
\DeclareFontShape{TU}{pcr}{b}{it}{<->"[LinLibertine_MBO.otf]"}{}
\DeclareFontShape{TU}{pcr}{bx}{n}{<->"[LinLibertine_MB.otf]"}{}
\DeclareFontShape{TU}{pcr}{bx}{it}{<->"[LinLibertine_MBO.otf]"}{}
\fi
\usepackage{hyperref}
\definecolor{navy}{HTML}{163049}
\definecolor{jade}{HTML}{006957}
\definecolor{rust}{HTML}{A54416}
\hypersetup{colorlinks=true,linkcolor=jade,citecolor=jade,urlcolor=jade}
\makeatletter
\renewcommand\section{\@startsection{section}{1}{0pt}{-2.1ex plus -.2ex minus -.2ex}{.85ex plus .2ex}{\normalfont\large\bfseries\raggedright\color{navy}}}
\renewcommand\subsection{\@startsection{subsection}{2}{0pt}{-1.55ex plus -.2ex minus -.2ex}{.65ex plus .2ex}{\normalfont\normalsize\bfseries\raggedright\color{jade}}}
\renewcommand\paragraph{\@startsection{paragraph}{4}{0pt}{1.1ex plus .2ex minus .2ex}{-.55em}{\normalfont\normalsize\bfseries}}
\makeatother
\DeclareFontShape{OT1}{cmr}{bx}{n}{<->cmbx10}{}
\begin{document}\raggedbottom\fontsize{10}{11.4}\selectfont
\twocolumn[{
\begin{center}
{\LARGE\bfseries\color{navy}TetrisDog XR\par}
\vspace{3pt}{\fontsize{13.2}{15}\selectfont\bfseries Evidence Verification under Shared Spatial Errors in Human-Robot Interaction\par}
\vspace{7pt}Zoe Li$^{1}$, Andy Peng$^{2}$, Qianshi Zou$^{2}$, and Xu Chen$^{1}$\\[3pt]
{\small $^{1}$University of Washington \quad $^{2}$Independent Researcher}\par\medskip
\includegraphics[page=1,width=0.98\textwidth]{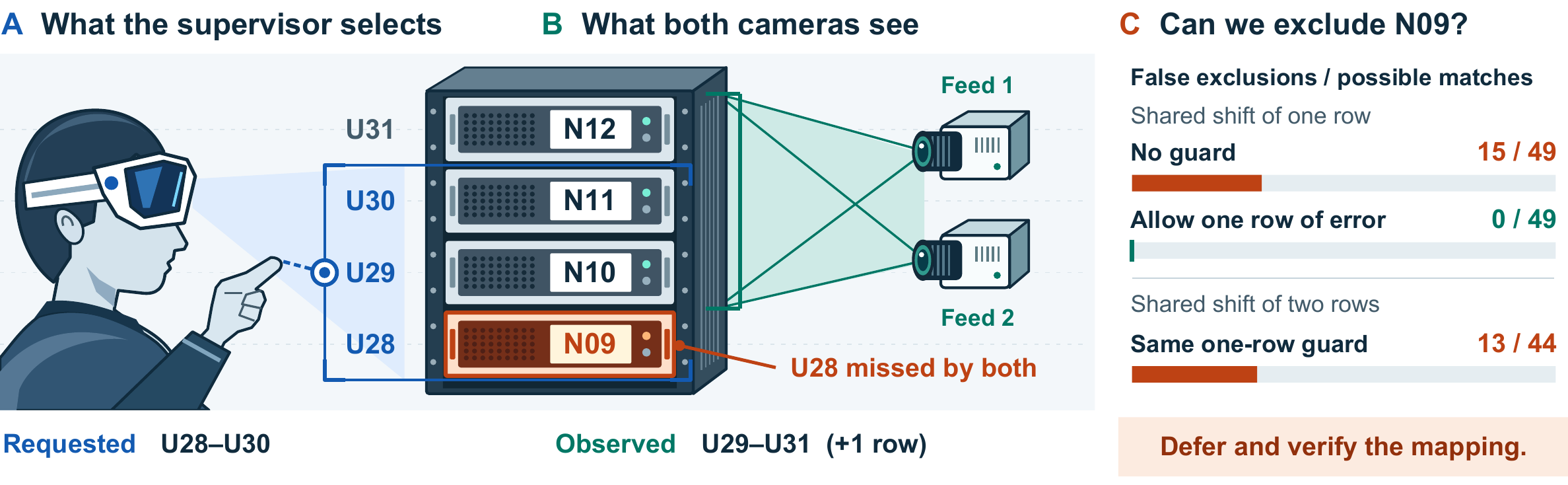}
\end{center}
\vspace{-6pt}\captionof{figure}{\textbf{Two cameras miss the same target in a simulated data center rack.} A supervisor asks for U28--U30. Both feeds cover U29--U31 because they share a transform. Only the schematic audit map shows N09 at U28. Opening another frame from the same misregistered view cannot establish absence.}\label{fig:overview}
\vspace{10pt}
}]
\noindent\textbf{\color{jade}Abstract.}
A robot can read every label correctly and still inspect the wrong equipment. For Physical AI systems, how can a supervisor tell whether two views independently verify the intended target? TetrisDog XR links each inspection decision to the observations and spatial references it depends on. In a synthetic data center rack audit, a shared one-row shift caused 15 false exclusions among 49 true matches. Allowing for that shift prevented all 15 but deferred 29 of 306 decisions. In a separate nine-center test, two feeds reporting the same wrong center led to 63 errors in 72 cases despite one truthful binary check. Under this information constraint, we prove the bound for deterministic policies that must name a center and remain correct on aligned inputs. Verifying target membership can require less information. In synthetic replay, adaptive verification matched the best fixed plan in coverage and saved 1.33\% in assigned cost while using more checks. We use a Mars rover image to illustrate when retrieving an archived frame suffices and propose transfer tests for advanced manufacturing and power grid inspection. Comparative human performance and field deployment remain untested.

\smallskip
\noindent{\small\textbf{\color{jade}Keywords}\quad Physical AI, human-robot interaction, extended reality, robotic inspection, evidence provenance, spatial registration, common-mode failures, active perception.}

\section{Introduction}
\hypersetup{pdftitle={TetrisDog XR: Evidence Verification under Shared Spatial Errors in Human-Robot Interaction},pdfauthor={Zoe Li, Andy Peng, Qianshi Zou, Xu Chen},pdfsubject={Human supervision of robotic inspection for Physical AI},pdfkeywords={human-robot interaction, Physical AI, extended reality, evidence verification, spatial registration, common-mode failure, active perception, data center rack inspection, advanced manufacturing, power grid inspection, Mars rover imagery}}
A technician asks a robot to inspect the left connector on an assembly fixture. Both cameras show a seated plug. If both use the same shifted fixture map, they may show the plug next to it. A power grid inspector faces the same question when a camera frames one of several similar insulator strings. \emph{Did the robot inspect the target the human selected?}

We study this problem for Physical AI using a data center rack with known row identities (Fig.~\ref{fig:overview}). A supervisor selects U28--U30 and asks whether node N09 is present. Both cameras return clear views of U29--U31. Neither shows N09. The missing row, U28, contains the target. Better label recognition cannot recover that row.

The next check depends on why evidence is missing. In a teaching example using NASA's Perseverance Mars rover imagery, the requested point lies outside the crop but inside the original frame (Appendix~B). A genuine occlusion may require a lateral view. A shared map error calls for an independently grounded location. These distinctions determine which conclusions a supervisor can defend under a deadline.

\paragraph{Contributions and scope.}
First, we derive check budgets under bounded reply errors and identify when a single reference preserves completion if one feed stays reliable (Proposition~4). Second, we bound what that reference can do when both feeds fail together (Proposition~5). Third, we test a ticket-level planner against fixed and myopic checks under matched budgets and explicit dependency failures. We translate these limits into a proposed factorial study of source recognition, timely decisions and transfer. An identity check never authorizes motion.

\paragraph{One ticket, three tests.}
Can the supervisor rule out N09 at U28? Scout's crossing tests whether a camera covered the selected location. Recorded scans and VR pointing errors test whether the display preserved that selection. Rack cards test whether agreement still supports exclusion when both views share a transform. Table~\ref{tab:map29} separates the units of analysis. Section~\ref{sec:panel} turns the failure cases into display requirements and a four-cell study.

\begin{table*}[t]
\centering\small
\caption{What each test can establish. Several tests reuse the same observations. A false exclusion is counted among possible matches. A deferral is counted among all queries in the indicated condition.}
\label{tab:map29}
\setlength{\tabcolsep}{4pt}
\begin{tabular}{@{}p{.206\textwidth}p{.343\textwidth}p{.398\textwidth}@{}}
\toprule
\textbf{Supervisor's question} & \textbf{Evidence and unit} & \textbf{Decision measure and scope}\\
\midrule
Was the region visible? & 192 scripted crossing decisions (Table~\ref{tab:coverage}). & 112 versus 192 view requests with identical decisions. Both policies held 15 of 24 empty crossings.\\[3pt]
Where did the selection land? & 5,456 UCI scans with 24 channels each, giving 130,944 sector queries (Fig.~\ref{fig:offset}). & At one channel of uncertainty, 6,924 queries need review. Archived VR endpoints model selection errors separately (Table~\ref{tab:replay}).\\[3pt]
Is the ticket still possible? & 54 synthetic card requests underlie 486 ticket--position pairs. Valid shifted subsets have 306 or 288 queries (Tables~\ref{tab:tickets} and~\ref{tab:guard}). & One row off, the guard reduces errors from 15/49 to 0/49 and defers 29/306. Two rows off, the same guard misses 13/44.\\[3pt]
Which check is worth its cost? & Seven-candidate examples (Table~\ref{tab:forced19}) and 36 replay settings on the same scans (Table~\ref{tab:where}). & The examples compare reply-error policies. Under a persistent fault, exact planning improves on restricted plans in 12 settings and ties in 24.\\[3pt]
Can both sources be wrong? & Nine centers, 72 true--decoy pairs, three fault assignments (Fig.~\ref{fig:cap21}). & At full budget, 0/144 wrong centers with one faulty feed and 63/72 with the same decoy in both.\\[3pt]
What did a person do? & One operator, two passes through 12 cases with hints (Figs.~\ref{fig:prototype} and~\ref{fig:pilot21}). & Eight of 18 correct decisions had a wrong diagnosis. Repetition and hints preclude a device or learning comparison.\\
\bottomrule
\end{tabular}
\end{table*}

\begin{figure*}[t]
\centering\includegraphics[page=2,width=0.985\textwidth]{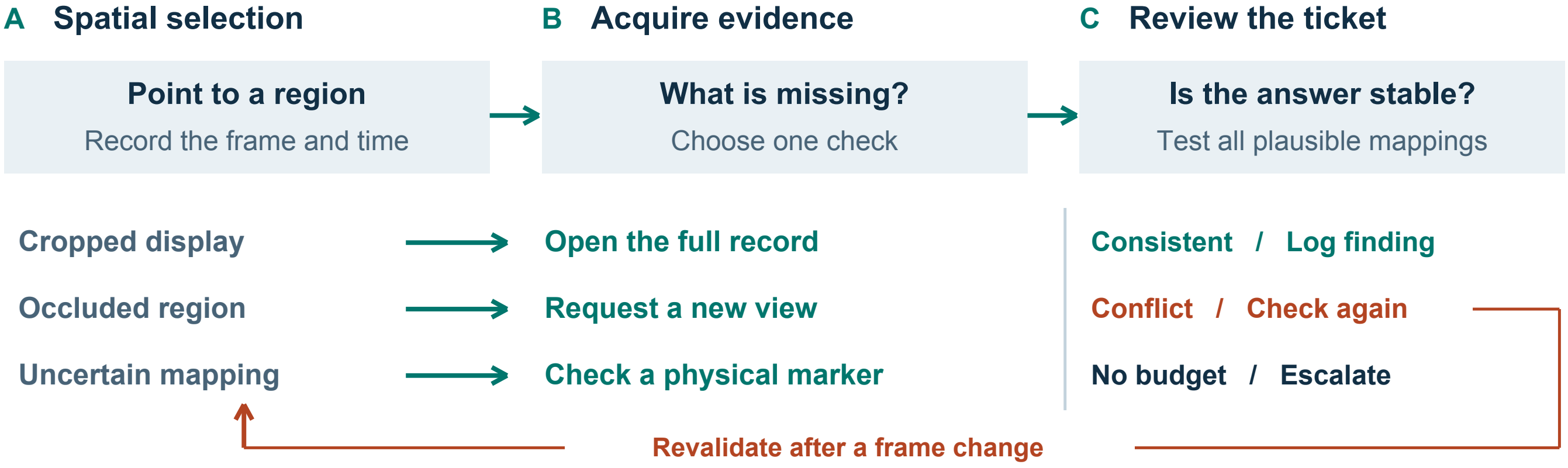}
\caption{A supervisory workflow for service tickets. A crop, an occluder and an uncertain coordinate transform require different checks. The operator records what changed and escalates unresolved cases. The interface has no authority to move equipment.}\label{fig:gap}
\end{figure*}

\section{Related work and supervisory decisions}
Wang et al.~\cite{wang} visualize a robot's field of view to help people anticipate what it can see. Richards et al.~\cite{richards} compare fault diagnosis with AR and tablet displays, including the option to replay sensor data. Participants favored the tablet. We therefore treat any benefit of immersion as an open question. Active perception asks whether a view reveals the target~\cite{an}. A further question is whether that view can distinguish two competing interpretations of the same target.

\begin{figure*}[t]
\centering\includegraphics[width=0.985\textwidth]{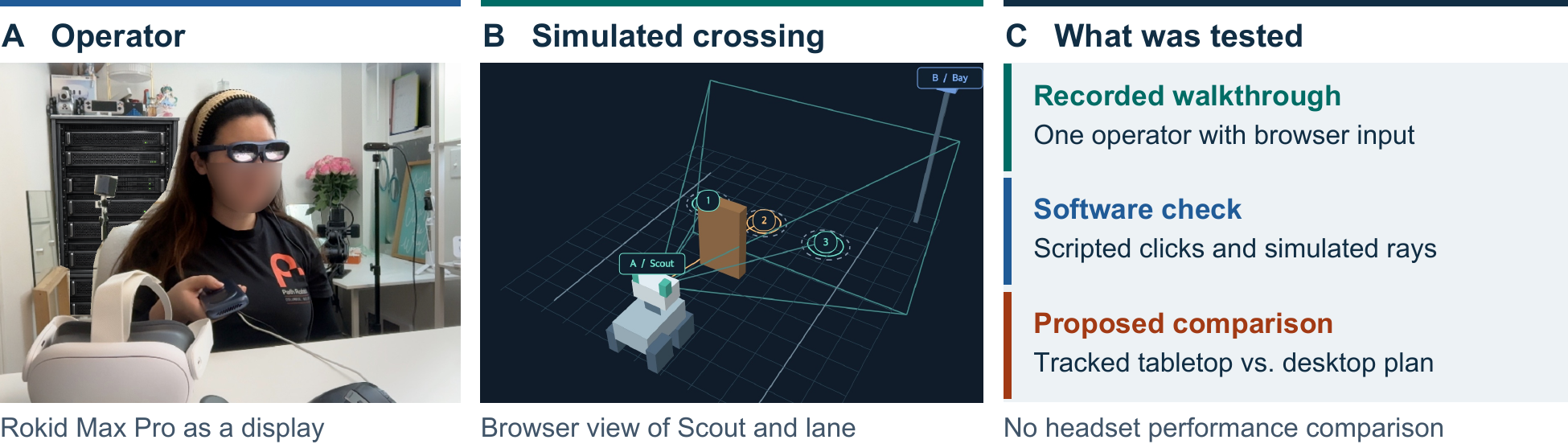}
\caption{A recorded walkthrough and its limits. (A) The operator wears a Rokid Max Pro driven by a Mac as an external display. The Quest 3 on the desk was unused. An AI-generated server rack replaces the cabinet behind the operator for illustration. (B) The browser renders Scout's simulated crossing and camera coverage. (C) Only the walkthrough involved an operator. The photograph and browser view illustrate the setup and do not establish headset tracking or physical robot control.}\label{fig:prototype}
\end{figure*}

KnowNo studies when planners should seek help~\cite{knowno}. RoboVQA distinguishes cognitive and physical interventions~\cite{robovqa}. VESPER tests whether a model can anticipate harm and stop~\cite{vesper}. For recovery, we separate deciding what to inspect from granting permission to act. We count requests, premature releases and unnecessary holds separately~\cite{lee}.

PIER checks whether observations justify executing a proposed manipulation~\cite{pier}. TWS-V links a visual proposal to its source, context, target and time interval, then validates replacements at dispatch~\cite{twsv}. Evidence--Authority Governance (EAG) distinguishes evidence from authority and checks for shared measurements~\cite{eag}. We ask which check a supervisor should choose when several spatial mappings still fit the observations and which exclusions to withdraw when a mapping changes. Table~\ref{tab:tasks} compares the questions studied in these evaluations.

\begin{table*}[t]
\centering\small
\caption{How the supervisory question changes across related tasks. The last column gives the corresponding question for our rack example. These are conceptual contrasts, not head-to-head performance comparisons.}
\label{tab:tasks}
\begin{tabular}{@{}p{.19\textwidth}p{.35\textwidth}p{.39\textwidth}@{}}
\toprule
Work & Focus of the study & Question at the rack\\
\midrule
Richards et al.~\cite{richards} & Diagnose faults using displays and replay. & Would reopening the frame recover the missing row?\\
Wang et al.~\cite{wang} & Communicate the robot's field of view. & Does the visible region cover the requested row?\\
JRDB-AVR~\cite{jrdb} & Score answers and their visual support. & Which observation actually supports this exclusion?\\
Recova~\cite{recova} & Restore a scene after a manipulation failure. & What evidence would justify resuming the task?\\
EAG~\cite{eag} & Assess evidence before authorizing an action. & Do the two views depend on one measurement?\\
\textbf{TetrisDog XR} & Choose a check under a stated fault model. & Can we still resolve the ticket after spending the only independent check? When must we withdraw the result?\\
\bottomrule
\end{tabular}
\end{table*}

\section{Designing for human supervision}
TetrisDog adapts a grid-routing exercise into a supervision task. We use Scout, a simulated wheeled robot, to isolate the coverage question from the rack ticket. The hidden patch plays the role of U28. Before feedback, the learner predicts what another view could resolve~\cite{kapur}. The interface records three stages so that success at one stage cannot erase an error at another.

\paragraph{Perception.} Learners compare Scout's field of view with their own and can toggle historical outlines. We score fault recognition separately from obstacle presence.

\paragraph{Understanding.} Learners diagnose normal operation, delay, repeated frames, occlusion, limited coverage or lost alignment. They can point to request a bay view or skip it. We score the target separately because a wide view can reveal a missed location.

\paragraph{Authorization.} We score \emph{Hold} or \emph{Resume} against the outcome after the indicated check and flag unsupported releases separately. A lucky guess earns no evidence credit.

\paragraph{Matched implementations.} The two WebXR views present the same 12 cases on a vertical plan or a virtual tabletop. They share targets, samples, panel, scoring and a $2.5^\circ$ ray tolerance. Both accept desktop clicks. A separate implementation targets Rokid AR Studio (Max Pro and Station Pro) using Play WebXR and the JSAR runtime~\cite{rokid}. It logs session start, binocular pose availability, central target selection and tracking loss. We exercised that path with simulated inputs. The panel walkthrough below used a Mac as host.

\section{When does a second view help?}
Scout's crossing isolates the first reason to request a new view: the selected area may never have been visible. Three probes were empty at 3.60~s. Any subset can become occupied at 3.80~s and remains fixed through the decision at 4.50~s. Simulated loss of alignment removes affected overlays. Probes cannot certify the space between them.

\paragraph{Two indistinguishable scenes.} With point 2 empty or occupied behind the screen in the simulated crossing, Scout returns the same observations, time and frame identifiers. A deterministic rule given only this record must make the same decision in both scenes. A new view of either visible point leaves the pair indistinguishable. A current, aligned view of point 2 separates them.

For each camera, we test whether each location falls within its viewing frustum and whether the segment to it intersects the screen. We discard unavailable or unaligned views, repeated frame identifiers and captures that predate the change or exceed 250~ms in age. This age limit is a classroom parameter. Let $F$ and $O$ be the sets of probes observed free and occupied in retained views. With $P=\{1,2,3\}$ the decision is
\[
 d(F,O)=\left\{\begin{array}{ll}
 \mathrm{hold} & O\ne\emptyset,\\
 \mathrm{resume} & O=\emptyset,\ F=P,\\
 \mathrm{unresolved} & \mathrm{otherwise}.
 \end{array}\right.
\]
An occupied report vetoes release even if another view disagrees. The selective policy requests one additional view only for an unresolved decision. Any remaining uncertainty keeps Scout stopped.

\begin{table}[!ht]
\centering
\caption{Decisions on 192 scripted crossings. Releases are errors on occupied crossings and desirable on empty ones. Requests include failed attempts. Selective and always-request policies each released 9 of 24 empty crossings (15 held). The uniform row gives an expectation.}
\label{tab:coverage}
\small
\setlength{\tabcolsep}{4pt}
\begin{tabular}{@{}lrrr@{}}
\toprule
 & \multicolumn{2}{c}{Releases} & Bay \\
\cmidrule(lr){2-3}
Policy & Occupied & Empty & requests\\
 & $(n=168)$ & $(n=24)$ & \\
\midrule
Fresh, no visible crate & 36 & 20 & 0\\
Fresh, all visibly free & 28 & 12 & 0\\
Validated onboard only & 0 & 4 & 0\\
Uniform allocation & 0 & 6.92 & 112\\
\textbf{Selective} & \textbf{0} & \textbf{9} & \textbf{112}\\
Also check before release & 0 & 9 & 116\\
Always request & 0 & 9 & 192\\
\bottomrule
\end{tabular}
\end{table}

\paragraph{When to ask for a view.} We crossed the six onboard conditions with four bay conditions (current, delayed, unaligned, offline) and all eight occupancy patterns. Each available bay view had wide coverage. The first two policies in Table~\ref{tab:coverage} test age but ignore repeated identifiers and alignment. The first allows unobserved locations. The second requires every location to appear free. Validating the onboard feed alone avoided false releases but released only four empty crossings.

Requesting a view only for unresolved cases matched all 192 decisions of the always-request policy with 80 fewer requests (41.7\%). Both policies released 9 of 24 empty crossings and held the other 15. The selective policy found 99 blocked crossings and left 84 unresolved. Allocating 112 requests uniformly without replacement would retain the four onboard releases and find five additional opportunities with probability $112/192$ each. The expected count is $4+5(112/192)=6.92$ after rounding. These are counts on a constructed grid. A request count does not measure human effort or elapsed time.

\paragraph{Where to aim.} With occlusion or limited coverage, each policy requested one narrow view in the same 16 unresolved cases out of 64. Only four returns were usable. Aiming at the gap resolved all four, central aim two and random aim $4/3$ in expectation. This advantage depends on screen and boundary placement.

\paragraph{When a stale frame looks current.} An old empty frame with a recent timestamp and advancing identifiers led to release in all seven occupied patterns. Checking before release cost four extra requests on the original grid and caught all seven with a current bay view. Both policies failed all seven when both feeds replayed the empty scene. Separately, an undetected one-probe shift caused one false release in seven occupied patterns with limited onboard coverage. These are constructed counterexamples.

\paragraph{Software controls.} With scripted diagnoses, desktop clicks and synthetic rays agreed on observations and scores for all 96 sequences per layout (12 cases, four target choices including skip, two decisions). Testing three simulated origins and offsets of $0,\pm2^\circ$ checks selection logic, not hardware tracking.

\paragraph{Panel walkthrough.} Figure~\ref{fig:prototype} shows the Mac-hosted walkthrough. The export identifies browser input and synthetic tasks. It cannot authenticate the display or establish an immersive session. We checked the event sequence and matched all 26 completed rows to their trial events. With hints enabled throughout, the log contains two ordered passes through the same 12 cases and two further trials. We use the complete passes to illustrate what the scoring system records. Of 18 correct final decisions in 24 trials, eight accompanied an incorrect diagnosis. Counting the final decision alone would have hidden those discrepancies. Repeated cases, fixed order and visible hints preclude a learning or device comparison.

\section{Does the display preserve the evidence?}

\begin{figure*}[t]
\centering\includegraphics[page=4,width=0.985\textwidth]{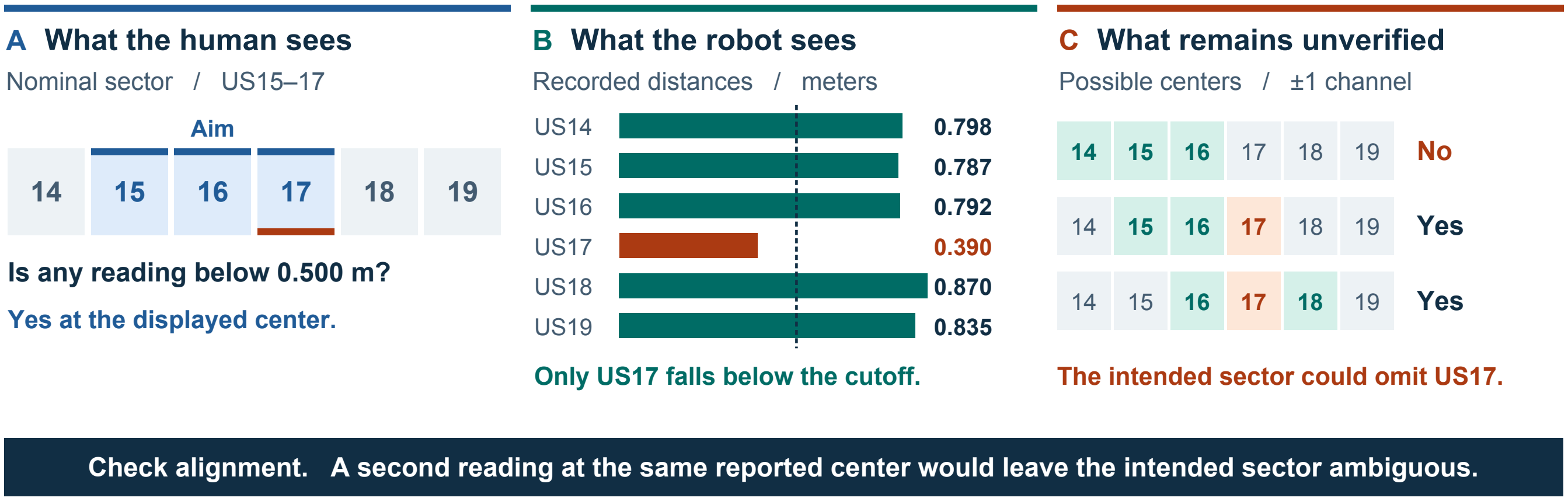}
\caption{One selection, three possible sectors. At the displayed center US16, channel US17 gives a low reading. Centering on US15 instead excludes it. The colored cells show sector membership. The pointer and uncertainty are simulated. Measurements come from SCITOS G5 scan 333, adapted from Freire et al.~\cite{uci} under CC BY 4.0.}\label{fig:offset}
\end{figure*}

Even with full coverage, a display can hide the observation that changes the verdict. We replace the three rack rows with three adjacent ultrasound channels so we can slide the selection across a fixed scan and ask whether it still contains a low reading.

We aligned two- and four-value summaries with 5,456 sequential scans of 24 ultrasound channels from four SCITOS G5 wall-following circuits~\cite{uci}. Driving actions are not release labels.

Is any reading below 0.500? This illustrative question has opposite answers for six pairs sharing a two-value summary. For example, rows 333 and 4155 share the summary $(0.787,0.759)$ but have minima 0.390 and 0.759. A flat display of the minimum would suffice.

\paragraph{When a display cannot support a decision.} Let $z$ be the displayed tuple and $n_0(z), n_1(z)$ the numbers of rows with each binary answer. Any deterministic rule forced to answer from the current tuple alone makes at least
\[
 E_{\min}=\sum_z\min\{n_0(z),n_1(z)\}
\]
errors. Each group gets one answer, so its minority must be wrong. Rounding two fields to one decimal raises the bound from 6 to 585.

\section{How pointing changes the evidence}
Holding the scan fixed, we now move the pointer to ask which selection errors warrant a second look. Prior work resolves targets in depth~\cite{gazeray}, detects targeting errors from behavior~\cite{targeterror} and relates ray motion to hit probability~\cite{kong}. A ray can land in the wrong cell and still return the correct answer if neighboring cells agree.

\paragraph{A rule for deciding when to ask again.} For scan $x$ and center $j$, let $y_j(x)$ equal one if the minimum of channels $j-1,j,j+1$ is below 0.500, with indices taken modulo 24. Suppose the intended center is any index within $r$ steps of the reported $j$. Define
\[
 S_r(x,j)=\{y_{j+d}(x): d=-r,\ldots,r\}.
\]
Report the common answer on a singleton set. Otherwise request alignment. This is minimal if the scan and bound are correct and no other cue distinguishes mappings. Any definite answer on a mixed set fails under at least one admissible mapping.

\paragraph{Replay.} We queried every center in every scan. Of 130,944 overlapping queries, 8,866 had a low reading at the nominal sector.

At $r=1$, 6,924 queries (5.3\%) require review, including 3,462 of 8,866 nominal positives (39.0\%). Figure~\ref{fig:offset} illustrates one such ambiguity. A scan-wide alarm would defer 41,544 queries.

Each of 1,731 positive scans has one contiguous run of positive centers. Checking both sides of its two boundaries gives four deferrals per scan. A true two-channel shift violates the assumed bound and leaves 1,731 misses and 1,731 false alarms. Increasing $r$ to two catches both at the cost of 13,343 deferrals.

\subsection{Which selections deserve a second look?}
To test which errors the panel should flag under observed pointing variability, we paired every scan and center $i$ with 20,640 archived VR endpoints~\cite{yu}, including outliers. Study 1 supplied 7,680 head selections (16 participants). Study 2 supplied 6,480 each by head and controller (18 participants). None involved Scout or sonar.

Project angular error $e$ along or across movement onto centered display cells of pitch $p\in\{1,2,3,5\}$ degrees. The reported cell is $j=i+d$ modulo 24, where $d=\lfloor e/p+0.5\rfloor$. Pitch is hypothetical. Count an error if the interface answers and $y_j\ne y_i$. Deferred cases remain unanswered.

\begin{table}[t]
\centering
\caption{Wrong answers left per 10,000 total queries. Study 2 controller, along movement, cutoff 0.500. All review policies defer 5.3\% ($r=1$), with fractional ties in expectation.}
\label{tab:replay}
\small
\begin{tabular}{@{}lrrrr@{}}
\toprule
Display pitch & $1^\circ$ & $2^\circ$ & $3^\circ$ & $5^\circ$\\
\midrule
No review &213.92&89.63&47.67&15.40\\
Uniform review &202.61&84.89&45.15&14.59\\
Nearest-edge review &201.07&81.65&40.20&9.98\\
Fitted risk &58.12&9.68&4.35&2.74\\
Neighbor disagreement &58.12&9.68&4.35&2.74\\
\bottomrule
\end{tabular}
\end{table}

\paragraph{Matched budgets.} Neighbor disagreement left fewer errors than uniform review or nearest-edge review in all 144 settings (three input sets, two axes, four pitches, cutoffs 0.4/0.5/0.6, radii 1/2). These checks reuse records. Only neighbor disagreement among these three uses the scan.

\paragraph{Fitted risk.} Estimate shift frequencies $q_d$ from Study 1 for each axis and pitch, leaving out the tested participant within Study 1. With uniform intended centers and independent shifts, rank each reported cell by $\sum_{d:y_{j-d}\ne y_j}q_d$. At the same budget fitted risk ties neighbor disagreement in all 72 settings at radius 1 (Table~\ref{tab:replay}). Why? Whenever
\[
\min(q_{-1},q_{+1}) > \sum_{d\notin\{-1,0,1\}} q_d,
\]
every flagged cell scores at least the left side and every unflagged cell at most the right. All calibration folds satisfy this sufficient condition. At radius 2, the methods tie in 42 settings and each wins 15.

\section{Testing the rule on rack inspection tickets}

Returning to N09, we replace the low reading with a matching node identifier to test when the panel may show \emph{excluded}. One visible match blocks exclusion. An apparent absence justifies exclusion only if the observation covers every plausible location. We modeled a synthetic server rack using the layout in NVIDIA's GB200/GB300 example~\cite{rack}. Compute trays occupy U11--18 and U28--37, separated by nine switch trays. We crossed reported rows U11--37 with 18 simulated tickets, one per compute node (Fig.~\ref{fig:rack}). We included exterior neighbors without wraparound.

\begin{figure*}[t]
\centering\includegraphics[page=5,width=0.985\textwidth]{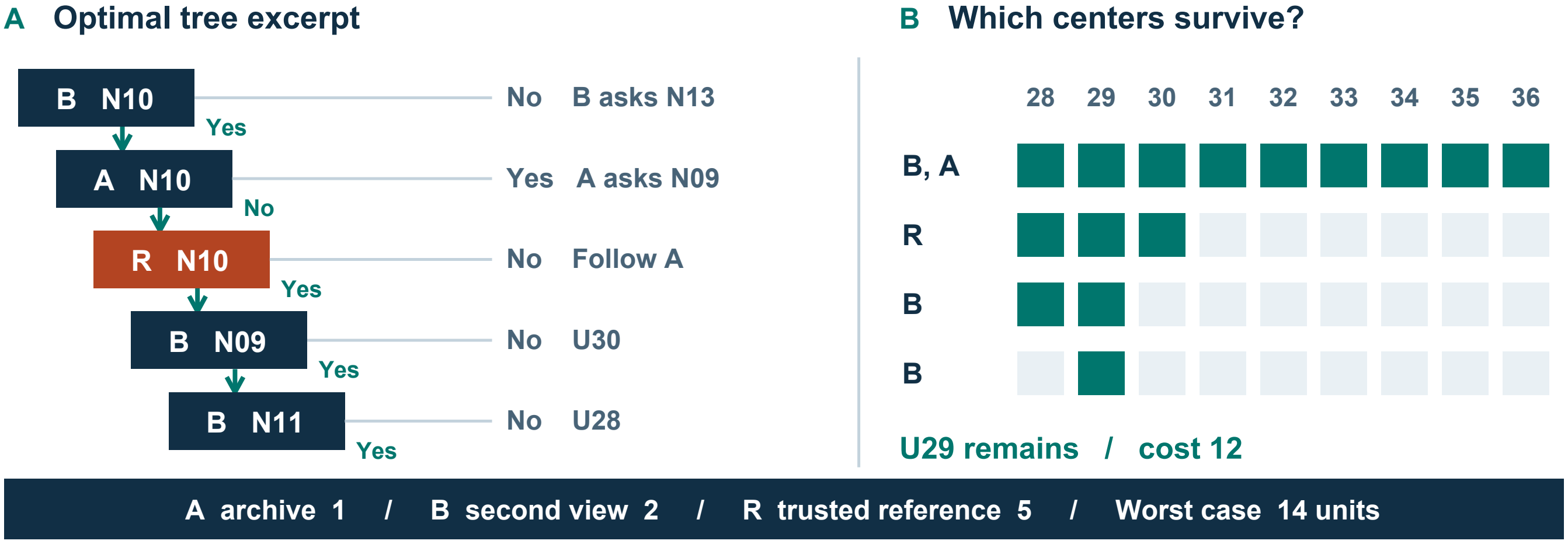}
\caption{One branch of the minimum worst-case cost tree. Each query asks whether a node belongs to a three-row window. The archive A describes U34 while B describes the intended U29. The reference R establishes which feed remains consistent. Filled cells show surviving centers. The highlighted path costs $2+1+5+2+2=12$ units. The most expensive path costs 14.}\label{fig:srpath}
\end{figure*}

\paragraph{Two ways to spend a check.}
In the rack example the operator can open the archive A, request a second view B, or consult a separately registered marker R once. Figure~\ref{fig:srpath} previews the persistent-source model derived in Section~\ref{sec:source}. A contradiction can leave every location feasible while making a single reference question decisive. If both views inherit a bad transform, even an accurate marker may answer too narrow a question.

\begin{figure*}[t]
\centering\includegraphics[page=6,width=0.985\textwidth]{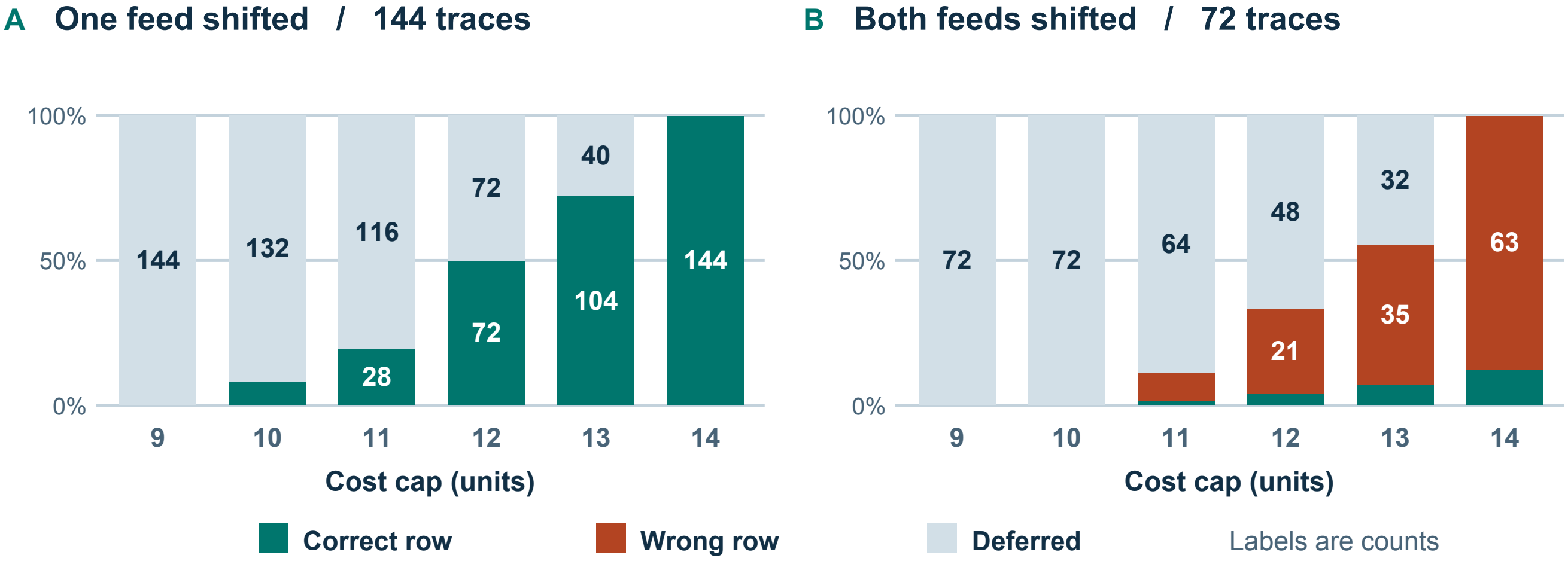}
\caption{Read the bars at caps 12 and 14 in each panel as the example path cost and the worst-case cost in Fig.~\ref{fig:srpath}. We truncate the fixed tree without replanning. Each bar partitions all trajectories in its panel, including unresolved ones. Numbers inside bars are counts. The right panel deliberately violates the reliable-feed assumption. Only the cost cap varies within a panel.}\label{fig:cap21}
\end{figure*}

\paragraph{What a larger budget buys.}
Figure~\ref{fig:srpath} follows one path to U29 for 12 units. Figure~\ref{fig:cap21} applies that same cap to every path, then raises it to the tree's worst-case cost of 14. We tested integer caps from 0 to 14, deferring before an unaffordable check. For each of 72 ordered true--decoy pairs, A, B or both reported the decoy. R always answered truthfully.

With one shifted feed (panel A), a cap of 12 resolved 72 centers correctly and deferred 72. At 14 all 144 were correct. With both feeds shifted (panel B), the same increase changed the counts from 3 correct, 21 wrong and 48 deferred to 9 correct, 63 wrong and none deferred. A larger budget exhausted the tree even when its reliability assumption failed. These counts measure center identification. The ticket analysis below measures false exclusions.

\paragraph{Type or identity?} At U29 the candidate nodes are N09, N10 and N11. For ticket N09 the supervisor must check identity, since U28 is a possible location. For N12 the same window rules out a match. With offsets $-1,0,+1$, 52 of 486 queries give conflicting matches. Each interior target has three ambiguous centers and the two endpoints have two each. Checking only where compute status changes misses 42 of 52. Without the ticket, a policy that misses none must check the union of all ambiguous centers, or $20\times18=360$ cases. At radius two the counts rise to 84 and 396. This difference measures the value of knowing the question on this layout. It provides no estimate of field workload. All resolved cases exclude a match. Confirming identity still requires a label.

\subsection{Reading a hidden target and its neighbors}
To test whether the panel can rely on a model's reading of adjacent labels when the center is hidden, we rendered 27 synthetic rack cards, each showing one center and two neighbors, and paired each with a copy in which only the center identifier was replaced by question marks. The correct response lists the three identifiers in order, with a null at the masked position. The model never sees the ticket or the reference answer.

\paragraph{Protocol.} We sent NVIDIA Nemotron 3.5 Super VL~\cite{nemotron} one $560\times328$ PNG per fresh Nebius Playground chat (54 interleaved requests, temperature 0, cap 1,024 tokens). We requested three case-sensitive labels in JSON, using null for unreadable entries. We scored exact triples from the displayed answers. An empty reply counted as a failure without retry. Its cause is unknown.

\paragraph{Results.} Of 54 attempts, 18 triples matched, 21 contained unknown identifiers and 15 produced no final reply. All 21 nonempty masked replies left the center null, yet 12 misread a neighbor. At U19 the model read S02 as 502. A missing center prevents exclusion, but a visible match can still trigger an identity check.

\subsection{Paired retrieval on the same tickets}
\paragraph{Decision rule.} We replayed each masked response first, with its intact counterpart available on request. A visible obstacle vetoes release in Scout. Here a visible ticket ID vetoes exclusion. If any entry matches the ticket, flag the row for identity verification. Exclude only if all three entries are available, belong to the vocabulary and differ from the ticket. Otherwise request the intact record once and defer if uncertainty remains. The always-request policy retrieves the record even after a veto and retains the veto. Hence agreement on vetoed cases follows by construction. The empirical questions are how often this saves a request and how often the resulting answer is wrong.

\begin{table}[t]
\centering\small
\caption{Rack replay over 486 ticket--position pairs. A false exclusion (FE) drops a possible target. The 52 possible matches and 434 true negatives come from the underlying three-row windows. Check means verify identity. FE is a subset of Exclude.}
\label{tab:tickets}
\setlength{\tabcolsep}{3.3pt}
\begin{tabular}{@{}lrrrrr@{}}\toprule
Policy & Fetch & Check & Exclude & Defer & FE\\\midrule
Masked only & 0 & 20 & 0 & 466 & 0\\
Literal match & 486 & 29 & 298 & 159 & 11\\
Always, validated & 486 & 29 & 136 & 321 & 0\\
\textbf{Selective} & \textbf{466} & 29 & 136 & 321 & 0\\
Perfect text, selective & 452 & 52 & 434 & 0 & 0\\\bottomrule
\end{tabular}
\end{table}

\paragraph{Results.} Across $27\times18$ pairs, selective retrieval saved 20 of 486 requests (4.1\%) versus 41.7\% at the crossing. It excluded 136 of 434 true negatives and deferred 321 times (Table~\ref{tab:tickets}). The literal baseline accepts even out-of-inventory strings in a complete array as evidence of a nonmatch. It falsely excluded 11 of 52 possible targets. Empty replies still deferred. Replacing both transcriptions with reference text while preserving the mask saved 34 of 486 requests (7.0\%). Most tickets therefore required additional evidence even with perfect reading. These are per-ticket lookups without caching, derived from 54 attempts. They are neither additional model calls nor independent trials.

\paragraph{Can agreement detect misregistration?} We added a check requiring both outer labels to be present and agree across views before accepting an exclusion. It preserved all 136 correct exclusions on aligned pairs. We designed these stress tests after examining the archived responses. We then replaced only the requested intact record with every in-bounds neighbor at offsets $\pm1,\pm2,\pm3$ having a valid complete response. Among 780 such lookups, 47 involved possible targets. Without the check, 29 were falsely excluded. The check deferred all 780, preventing those errors at the cost of all coverage on this subset.

\begin{figure*}[t]
\centering\includegraphics[page=7,width=0.985\textwidth]{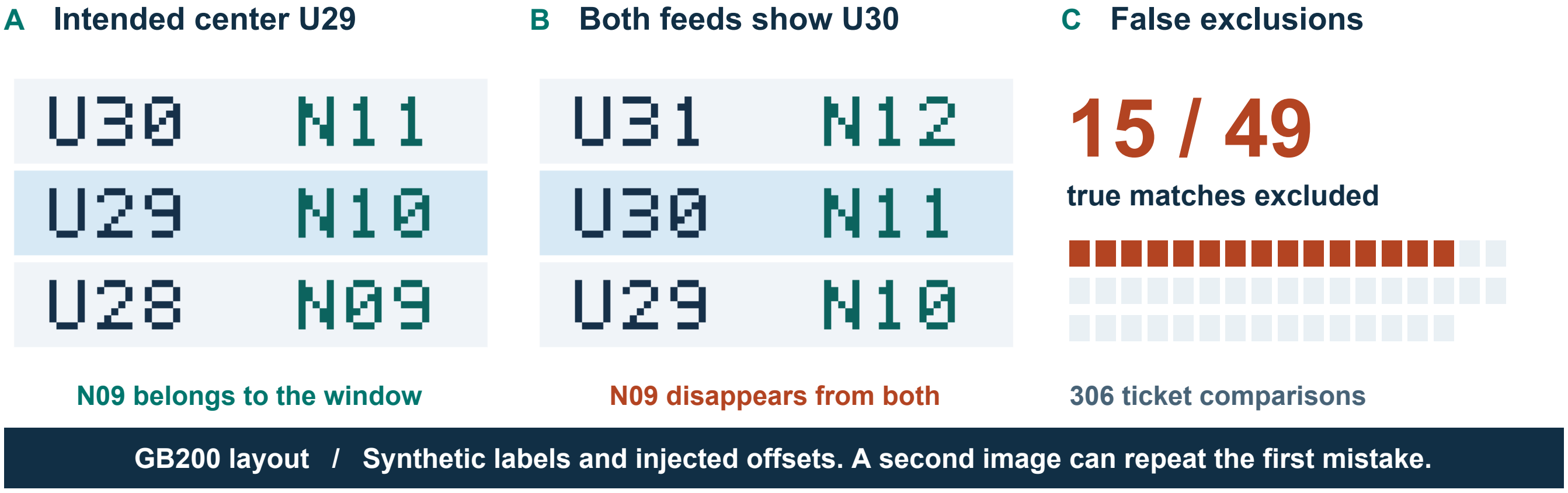}
\caption{The shared-offset stress test uses a one-row shift on synthetic cards following the NVIDIA rack example~\cite{rack}. Both feeds describe U30 instead of U29, so both omit N09. Of 306 ticket comparisons, 49 were true matches and 15 were incorrectly excluded. No production rack was inspected.}\label{fig:rack}
\end{figure*}
\paragraph{Shared failure.} Finally we shifted both views by one row in either direction, retaining in-bounds pairs with a valid intact response. Across 17 directed substitutions and 18 tickets each, 49 of 306 combinations contained a possible target in the original window. Despite agreement, 15 of those 49 were falsely excluded (Fig.~\ref{fig:rack}). The two stress tests condition on different subsets. They establish failure modes, not field error rates. For example, a separately registered rack marker could reveal the shift that the two reads miss.

\subsection{What does protection against a shared shift cost?}
\label{sec:guard}
We revisited the same synthetic labels after seeing the failures. Let $W(u)$ denote the three labels centered on row $u$. A valid intact reply identifies a unique observed center $v$ in the example map. The guard receives the ordered labels, ticket $t$ and an assumed radius $r$. It has no access to the true center $u$ or injected shift. A visible match still triggers an identity check. Otherwise the interface may exclude $t$ only if
\[
 t\notin\bigcup_{k\in C_r(v)}W(k),\quad
 C_r(v)=\{k: |k-v|\leq r\}.
\]
Here $k$ ranges over integer centers from 11 to 37. The interface defers a disputed exclusion. A missing or nonunique map match also defers. If the labels and map are correct and $|u-v|\leq r$, the union contains $W(u)$, so an exclusion cannot discard a possible target. This is a conditional statement about ticket membership. It gives no permission to move.

\begin{table}[!ht]
\centering\small
\caption{Shared offsets on synthetic tickets. Each row counts the same tickets within an injected shift $s=|u-v|$. FE counts false exclusions among possible matches. Check requests identity verification.}
\label{tab:guard}
\setlength{\tabcolsep}{4pt}
\begin{tabular}{@{}rrrrrrr@{}}
\toprule
$s$ & $r$ & Queries & Check & Exclude & Defer & FE\\
\midrule
0 & 0 & 162 & 26 & 136 & 0 & 0/26\\
0 & 1 & 162 & 26 & 121 & 15 & 0/26\\
\midrule
1 & 0 & 306 & 50 & 256 & 0 & 15/49\\
1 & 1 & 306 & 50 & 227 & 29 & 0/49\\
\midrule
2 & 0 & 288 & 47 & 241 & 0 & 28/44\\
2 & 1 & 288 & 47 & 213 & 28 & 13/44\\
2 & 2 & 288 & 47 & 189 & 52 & 0/44\\
\bottomrule
\end{tabular}
\end{table}

We enumerated both directions of each nonzero shift and counted aligned pairs once. Nine intact replies matched an ordered window. All nine were exact (U29--U37). The aligned subset therefore covers 162 of the original 486 queries. Table~\ref{tab:guard} isolates location error on these legible inputs. At one row, the guard withdrew 29 exclusions, including 15 errors and 14 correct exclusions. At two rows the same guard still excluded 13 possible matches. The denominator changes across shifts because we omit out-of-range substitutions. These are deterministic replays of reused cards, not independent observations.

\paragraph{Implication for XR.} Highlight the rows that enter or leave the query as the mapping varies. If the assumed radius lacks support, the operator needs a separate location reference. A second image tied to the same transform cannot validate that radius.

\section{How many checks resolve a shared offset?}
\label{sec:td17}
If one pointer offset affects an entire batch of tickets, how many checks must the panel reserve before promising a decision? We build on bounded-error comparison
search~\cite{td17rivest} and decision-relevant active
testing~\cite{td17golovin}. Our objective is the weight of the
individual decisions that still lack support in the worst case.
Several registrations may support exactly the same decisions.

\paragraph{What qualifies as new evidence.}
One unknown registration $i\in\{1,\ldots,m\}$ persists across a batch.
The known binary matrix $G$ gives the required decision $G_{ij}$ for
each possible registration and task $j$. Each task has weight $w_j>0$.
A check of column $q$ obtains a fresh binary answer at the
\emph{independently registered} location for that task. It costs one
unit. Across the whole batch, at most $e$ replies may disagree with
$G_{iq}$, at arbitrary times. We assume no probability law. Checks
can be repeated under this same total error bound. A reread using
the original frame of reference can return the same answer under every
candidate registration. In this case an adversary can keep all candidates
feasible indefinitely. The probes below are simulated reference checks,
not additional observations in the source logs.

\paragraph{A tight decision certificate.}
Let $F$ be the registrations consistent with a transcript under the
error bound. The least unresolved weight compatible with zero wrong
outputs for every feasible registration is
\begin{equation}
 U(F)=\sum_j w_j\,\mathrm{1}\!\left\{
       |\{G_{ij}:i\in F\}|=2\right\}.
 \label{eq:td17loss}
\end{equation}
Indeed, reporting a mixed column fails in one of two worlds producing
the transcript. Reporting every unanimous column attains the bound.
This complements a forced-classification error count by making the
cost of withholding explicit. If $F$ is empty, the interface should
withdraw its certificate and request registration again.

\paragraph{Choosing the next check.}
Write $S_h$ for candidates with exactly $h$ mismatches, $0\le h\le e$.
Initially $S_0$ contains all candidates and all other layers are empty.
Let $F=\bigcup_h S_h$ and $A_{qa}=\{i:G_{iq}=a\}$. After answer $a$,
the new layer is
\begin{equation}
 S'_h=(S_h\cap A_{qa})\cup(S_{h-1}\cap A_{q,1-a}),
 \qquad S_{-1}=\emptyset .
\end{equation}
With $V_0(S)=U(F)$, the optimal residual under $b$ remaining checks is
\begin{equation}
 V_b(S)=\min\left\{U(F),\,\min_q\max_{a:F'\ne\emptyset}
           V_{b-1}(S'(q,a))\right\}.
 \label{eq:td17dp}
\end{equation}
For each first check, all feasible answer branches must be covered.
Conversely, optimal continuations on these branches realize their
maximum. Induction proves equality. A constant check cannot improve
the worst case. We group identical and complemented columns, preserving
their combined loss and mapping the chosen check back to a physical
index. Each registration occupies one layer or is excluded, giving
at most $(b+1)(e+2)^m$ memoization keys. The general procedure is
exponential in the number of registrations.

\subsection{An exact reduction for ordered registrations}
Suppose every task column changes value at most once in registration
order and every nonconstant column is available as a check. Set
$W_1=0$ and
\[
 W_{i+1}-W_i=\sum_{j:G_{ij}\ne G_{i+1,j}} w_j .
\]
Given allowed residual $\tau\ge0$, partition the ordered rows greedily.
Starting at row $s$, take the longest block ending at $t$ with
$W_t-W_s\le\tau$, then restart at $t+1$. Let $K$ denote the number of
blocks. Write $L_e(K)$ for the minimum worst-case depth to identify
one of $K$ ordered keys by threshold comparisons with at most $e$
erroneous replies.

\paragraph{Theorem 1 (exact check budgets).}
The least adaptive and fixed worst-case budgets attaining residual
at most $\tau$ are, respectively,
\begin{equation}
 B_{\rm adapt}=L_e(K),\qquad
 B_{\rm fixed}=(2e+1)(K-1).
 \label{eq:td17chain}
\end{equation}
\emph{Proof.}
For every nonempty $F$, even with gaps, a task varies precisely when
it differs at the extreme rows. Thus $U(F)=W_{\max F}-W_{\min F}$.
Successive block starts have distance greater than $\tau$ in $W$.
No two starts can reach the same terminal transcript. On the starts,
every available check is a threshold up to complementation or is
constant. Restriction therefore gives the adaptive lower bound.
Conversely, each greedy cut has a positive increment and hence an
available column that changes there. Lift a comparison tree on block
indices to these cuts. Identifying the block leaves at most $\tau$
unresolved weight, including under the allowed errors.
For a fixed schedule, adjacent starts need answer strings at Hamming
distance at least $2e+1$, since otherwise their radius-$e$ balls
overlap. A threshold separates at most one adjacent pair of starts.
Repeating every block cut $2e+1$ times attains the lower bound by
majority. \hfill$\square$

We search for the least attainable tolerance and lift the resulting
tree. For $e=0$, $L_0(K)=\lceil\log_2 K\rceil$. For larger $e$ we solve
the reduced comparison problem exactly. Counting distinct transcripts
after padding to depth $b$ yields the necessary bound
$2^b\ge K\sum_{h=0}^{\min(e,b)}\binom{b}{h}$, since the first location
at which two lie patterns differ produces different transcripts for
the same key. This bound can be loose. For $K=5,e=1$ it allows five
checks, whereas the comparison recursion requires six.

\paragraph{Scaling at fixed depth.}
Let $C_e(b)=\max\{k:L_e(k)\le b\}$. Precompute this capacity
and the small ordered trees independently of the task weights.
For integer gap weights with total $D$, binary search for the
least $\tau$ with $K(\tau)\le C_e(b)$. Each feasibility check is one
linear scan of the gaps. Given gap weights and a representative
test for every positive gap, compilation costs
$O(m\log(D+2)+2^b)$ after precomputation. This does not include
reading a dense task matrix. The capacity calculation itself can
be expensive for large $b$.

With six checks the capacity falls from 64 ordered blocks to seven
when one reply may be wrong. A separate comparison recursion rules
out eight. We verified every allowed reply path for every key in 16
synthetic chains (100 to 100,000 rows, unit and periodic gap weights,
zero or one error). With 100,000 rows and unit gaps the optimal
residual rises from 1,562 to 14,285. These are unresolved tasks,
not incorrect outputs. The scaling result requires single crossing.

\paragraph{Geometry and its limits.}
For a 24-sector ring with a single run of $l$ positive decisions,
let $G_{dj}=y_{(j-d)\bmod 24}$ for $d=-r,\ldots,r$.
If $\min(l,24-l)\ge 2r$, no column can cross twice. Two unit-weight
decisions flip at each step. Then
$K=\lceil(2r+1)/(\lfloor\tau/2\rfloor+1)\rceil$ and
$V_b=2(\lceil(2r+1)/2^b\rceil-1)$ for $e=0$.
A three-sector run at $r=2$ violates the condition. For $e=1,\tau=0$,
the exact fixed budget is nine, whereas extending the threshold
calculation blindly would give twelve. Outside the ordered case we
use Eq.~\eqref{eq:td17dp}. For fixed full resolution we minimize
$\sum_q x_q$ over nonnegative integer multiplicities with
$\sum_{q:G_{iq}\ne G_{kq}}x_q\ge 2e+1$ for every pair with different
output rows. Disjoint error balls prove necessity and sufficiency.

\subsection{Replay and counterexamples}
\paragraph{Unit of analysis.}
We use 5,456 SCITOS G5 scans~\cite{uci} to vary which pending decisions a single check can settle. A sector is positive
if any of its three circularly adjacent readings is below the stated
threshold. Each scan defines one batch of 24 decisions. A common
offset within a batch differs from the earlier independent endpoint
perturbations. The policy sees the scan template and the candidate
range, never the correct offset. We sum per-batch worst cases, with
no cross-scan pooling. All checks, shifts, priorities and reply errors
are constructed. We report an exploratory grid with thresholds
$0.4,0.5,0.6$, radii $1$ through $4$, $e\in\{0,1\}$ and budgets
$0$ through $7$. Repeated scans and settings are dependent.

\begin{table}[t]
\centering
\caption{Sum of minimum worst-case check budgets for full resolution
at threshold 0.5. Each row has 1,731 ambiguous batches and 3,725
invariant batches. Repeat runs an optimal clean tree with each check
repeated $2e+1$ times. Fixed schedules may depend on the template.}
\label{tab:td17cost}
\begin{tabular}{ccrrr}
\hline
$r$ & $e$ & Fixed & Repeat & Adaptive\\ \hline
2 & 0 & 6,419 & 5,193 & 5,193\\
1 & 1 & 10,386 & 10,386 & 8,655\\
2 & 1 & 19,257 & 15,579 & 10,386\\
3 & 1 & 25,256 & 15,579 & 10,386\\
4 & 1 & 29,468 & 20,772 & 12,117\\ \hline
\end{tabular}
\end{table}

At $r=2,e=1$ and threshold 0.5, 1,226 ambiguous batches satisfy
the single-crossing condition and 505 do not. The two groups need
twelve and nine fixed checks respectively. Both need six adaptive
checks (Table~\ref{tab:td17cost}). Thus adaptation lowers the total worst-case budget by
46.1\% against optimal fixed schedules and 33.3\% against repetition.
At five checks per batch, optimal fixed schedules leave 5,914
decisions unresolved versus 3,462 adaptively. Greedy volume balancing
and one-step residual minimization also attain 3,462.
This comparison measures the value of adaptation, not a unique
advantage for exact planning or a reduction in operator time.

\paragraph{When does planning matter?}
We compare five greedy rules. They balance feasible counts, balance
remaining transcript volumes, minimize immediate residual, minimize
residual under a hypothetical clean split, or query the highest
aggregate partition weight. The two loss rules minimize the larger
child loss and then the sum. For volume, a candidate with $h$ errors
and $k$ checks left contributes $\sum_{i=0}^{\min(k,e-h)}\binom{k}{i}$.
We optimize continuation over all tied actions within each rule.
A hindsight comparator takes the best of these five per instance.
It is an optimistic reference unavailable to the operator.

At threshold 0.5 we assigned each of the 24 sectors in turn weight
$1,2,4,7$ or $23$, all others one, sweeping $r=2,3$, $e=0,1$ and
$b=1,\ldots,6$. Only two of these 120 settings improved on hindsight,
both at $r=3,e=1,b=4$, with weights 7 and 23. At weight 7, total
worst-case unresolved weight fell from 271,751 to 270,741 (0.37\%).
Of $5,456\times24$ scan--priority pairs, 41,544 had any ambiguity,
and 1,010 improved. These are two priority positions on a single pattern
up to rotation across 505 scans. For a run at sectors 1--3 with
sector 6 prioritized, exact planning first asks about sector 4,
then sector 23 after a negative answer or sector 6 after a positive
one. Worst unresolved weight is seven versus eight for each greedy
rule and the optimal fixed schedule. Independent enumeration of
raw transcripts confirms the gap. Exhausting all eight-bit templates
over the same radii and error bounds with budgets 1--7 yields
0/7,168 strict gains with uniform weights and 256/57,344 when each
position in turn has weight seven. This is a narrow separation.

\paragraph{Transfer and failure boundary.}
We return to the 17 shared rack substitutions to count how many deferred tickets further checks can settle. For each window we test 18 predicates over the nominal and in-bounds neighboring centers. Each simulated check asks whether one named
node occurs in the intended three-row window. The known reference layout supplies the possible
windows. Prior to new checks, 61 of 306 decisions are withheld,
including all 15 earlier false exclusions among 49 possible matches.
With $e=1$, three simulated checks per window leave at most 28
unresolved in total and five suffice for zero. This is a template
audit, not a new vision-model run. A possible match still requires
identity verification.

A sector example shows why the panel must also state its error allowance. With a four-sector run
at 1--4, $r=2$ and true offset $+2$, the correct answer at sector 3
is one. Replies $0,1,0$ to repeated checks make the one-error policy
infer $-2$, reversing eight decisions. Under D2 (Section~\ref{sec:panel}), the panel must withdraw an exclusion if a revised map makes the ticket column mixed again. Under D3, it should show the checks needed for the chosen tolerance (Theorem~1) only when the ordered model applies.
No operator performance or robot safety claim follows from this replay.

\section{When does exact planning strictly improve on greedy checks?}
\label{sec:strict}
With four checks left, should the XR panel recommend the row that looks most informative now or one that leaves a better follow-up? Both planners can react to replies, so we hold information, budget and error bound fixed and vary only the next check. The following analysis uses constructed cases selected to understand the observed separation. It estimates no population frequency.

\subsection{A test for a strict planning advantage}
For a state $S$ with $b>0$ checks left, write $Q(S)$ for all columns that vary across feasible registrations. For each of the five rules above, let $A_i(S,b)\subseteq Q(S)$ contain \emph{every} best-scoring check, retaining ties. Partition weights are computed once on the original matrix, combining identical or complementary columns. Clean splits use the current feasible set before applying the error allowance. Let $G_i$ be the value of Eq.~\eqref{eq:td17dp} with actions restricted to $A_i$ at every node. We compare two optimistic benchmarks:
\begin{align*}
 H_b(S)&=\min_{1\le i\le5}G_{i,b}(S),\\
 M_b(S)&=V_b(S)\ \text{restricted at each node to }\bigcup_i A_i(S,b).
\end{align*}
$H$ selects a single rule in hindsight for an instance. $M$ can switch rules after each reply and uses optimal lookahead to break ties. Neither comparator requires a particular implementation of tie breaking. Their values obey $V_b\le M_b\le H_b$.

\paragraph{Proposition 2 (a checkable separation criterion).}
For tolerance $t$, let $R_b^A(S,t)$ mean that a tree restricted to action set $A$ can achieve worst-case residual at most $t$. Return true if $U(F)\le t$, and otherwise false if $b=0$. In the remaining cases return
\[
 \bigvee_{q\in A(S,b)}\ \bigwedge_{a:F'\ne\emptyset}
 R_{b-1}^A(S'(q,a),t).
\]
At $t=V_b(S)$, exact planning strictly beats $H$ precisely when all five individual tests fail. It strictly beats $M$ precisely when the union test fails. A local sufficient witness is a state at which every threshold-preserving action lies outside the union, provided every successful tree must reach that state on some feasible branch.

\emph{Proof.} A tree meeting the threshold either stops with acceptable loss or makes an admissible check with a successful subtree for each feasible answer. Joining those subtrees proves the converse by induction. At the optimum a restricted tree can tie only by passing the test. Testing the union at each node permits switching on different branches, whereas taking the disjunction of five tests at the root commits to one rule. \hfill$\square$

\subsection{A sharp priority threshold on the sector ring}
\label{sec:ring19}
To model one urgent ticket, we vary the priority of a single sector in the 24-sector ring. We keep the run at 1--3, seven shifts $-3,\ldots,3$, one allowed erroneous reply and four checks. Give sector 6 weight $w\ge1$ and every other sector weight one. Only sectors 22--24 and 1--6 vary. The following result quantifies the full weight range behind the example in Section~\ref{sec:td17}.

\paragraph{Proposition 3.}
Set $p(w)=\max\{6,w+1\}$. For real $w\ge1$ the root values satisfy
\begin{equation}
 V_4=M_4=\min\{7,p(w)\},\quad H_4=\min\{8,p(w)\}.
 \label{eq:weight19}
\end{equation}
Thus $V_4<H_4$ exactly for $w>6$. The gain grows linearly to one at $w=7$ and then saturates. Switching rules closes the entire gap on this family.

\emph{Finite verification.} At any leaf the loss is $a+cw$, with $a\in\{0,\ldots,8\}$ and $c\in\{0,1\}$. Minima and maxima select one of these lines. Comparing sums of two child losses also allows intercepts through 16 and slopes through 2. Every possible change of ordering therefore occurs at a half-integer no larger than 16. Count and volume rankings are weight independent. On each open interval the ordering of all lines, all score ties and the candidate expressions in Eq.~\eqref{eq:weight19} are fixed. Equality at an interior point certifies the interval because distinct lines cannot meet inside it.

We evaluated the recursion with exact rational weights $w=i/4$ for $i=4,\ldots,65$. These 62 evaluations cover 31 boundary points, 30 bounded intervals and the tail above 16. All satisfied Eq.~\eqref{eq:weight19}. A separate enumeration that reconstructed feasible shifts directly from answer histories agreed at $w=5,6,7,23$. \hfill$\square$

\subsection{A case where even switching fails}
Can the panel always find the best next check by switching among its five greedy rules? We searched synthetic binary matrices for a counterexample and simplified the weights while preserving a strict gap. Table~\ref{tab:forced19} gives all eight checks in the resulting instance. Encode column $q$ by $m_q=\sum_{i=1}^7 2^{i-1}G_{iq}$. Thus the first column is positive at registrations 2, 3 and 6. Each column is both a task and a unit-cost check. Again $b=4$ and $e=1$.

\begin{table}[t]
\centering\small
\caption{A reproducible separation with seven registrations. Each cost fixes the indicated next check and optimizes all later choices without restriction. The final two rows condition on a zero reply to check 1.}
\label{tab:forced19}
\setlength{\tabcolsep}{3.25pt}
\begin{tabular}{@{}lrrrrrrrr@{}}\toprule
Check & 1&2&3&4&5&6&7&8\\\midrule
Column mask &38&31&3&10&36&55&2&43\\
Weight &2&2&3&1&1&1&1&1\\\midrule
Root cost &\textbf{7}&8&8&8&8&8&8&8\\
Cost after zero &8&8&8&8&8&\textbf{7}&8&8\\
Greedy eligible &Y&N&Y&Y&Y&N&Y&Y\\\bottomrule
\end{tabular}
\end{table}

\paragraph{Why the second check matters.} Only check 1 can attain seven at the root. After reply zero, registrations 2, 3 and 6 have spent their error allowance. All seven remain feasible. Only check 6 preserves a worst-case residual of seven. Its mask 55 separates registrations 4 and 7 from the other five. None of the five rules selects it, even with all ties retained. Hence the union test fails at seven. The first reply can indeed be zero, so every restricted tree incurs at least eight. Direct recursion gives eight for each single rule and for switching. Independent raw-history enumeration confirms $(V_4,M_4,H_4)=(7,8,8)$.

Switching rules suffices on the ring but fails on the matrix. For D3 (Section~\ref{sec:panel}), the distinction matters at the second prompt. All seven rows still appear possible, yet only check~6 keeps the worst-case unresolved weight at seven. The panel should preview what each choice leaves unresolved at the deadline. Its frequency on physical robots remains unknown.

\begin{figure*}[t]
\centering\includegraphics[page=8,width=0.985\textwidth]{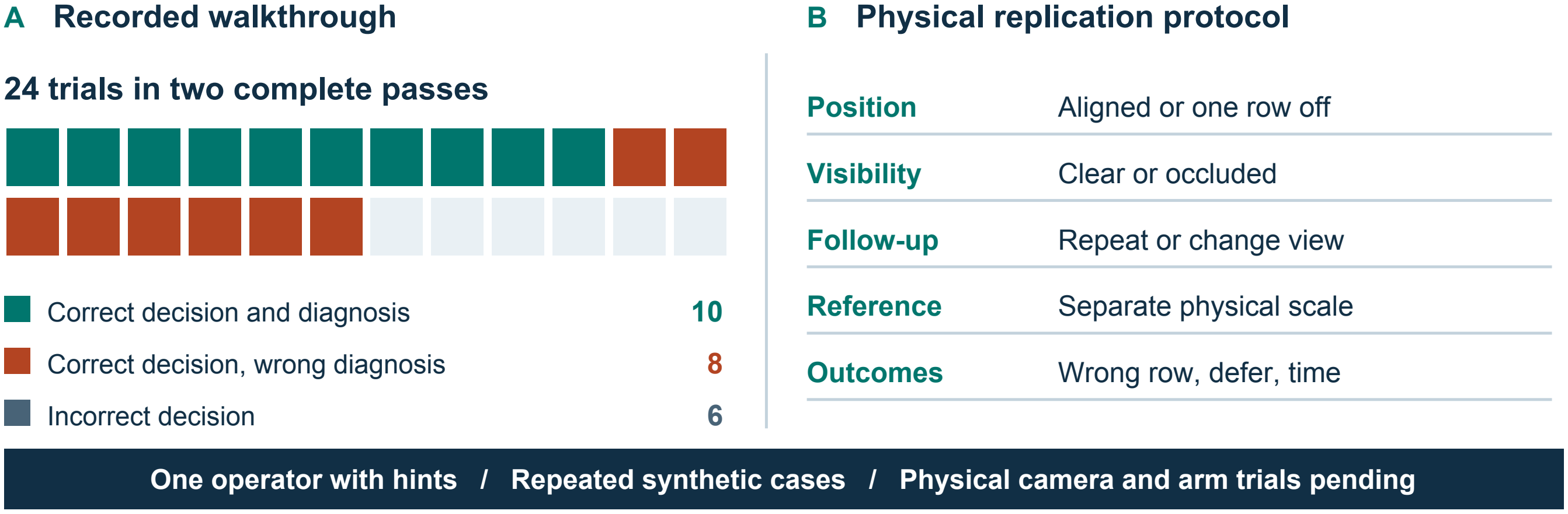}
\caption{A single operator completed two passes through the same 12 crossing cases with hints. Cells group outcomes, independent of trial order. The proposed tabletop protocol on the right has no measured camera or arm outcomes yet.}\label{fig:pilot21}
\end{figure*}
\section{Robust active verification when a source stays wrong}
\label{sec:source}
What should the XR panel recommend when one feed can stay wrong throughout the inspection, and what changes if both feeds share the error in Fig.~\ref{fig:overview}?

\paragraph{One fault across many checks.}
We study a separate fault model. Two feeds, A and B, can each be
queried about any binary task column. At least one unknown feed gives
the correct answer to \emph{every} query in the batch. The other may
answer arbitrarily, even inconsistently. One additional binary check
R uses an independently registered reference assumed correct. It can
be used at most once. The positive costs are $a,b,c$, respectively,
with $c\ge\max(a,b)$. We minimize worst-case cost to settle every
task. Work on persistent noisy tests studies how outcomes can remain
unreliable on repetition~\cite{jiaSource}. Here a single faulty feed
can affect many different tests, and the objective is worst-case cost
under a hard limit on reference use.

\paragraph{What the interface must retain.}
Merge registrations with identical task vectors. Keep two sets $X,Y$
of remaining rows. $X$ contains those consistent with all A and R
answers, and $Y$ uses B and R. Initially both contain all rows.
For answer $z$ let $Q_z$ be the rows predicting $z$ on the chosen
task. Intersect $X$ with $Q_z$ for A, $Y$ for B and both for R.
The exact feasible set is $X\cup Y$. Every retained row explains
the history by taking its supporting feed as truthful. Conversely,
a feasible row has such a feed. A unanimous column is settled.
An empty union or a changed frame invalidates the batch.

\paragraph{Proposition 4 (when to spend the reference).}
After R is spent, full resolution is possible exactly when the
nonempty union is a singleton or one supporting set is empty.
Consequently, while both feeds remain possible, an R query preserves
guaranteed completion if and only if \emph{each} nonempty answer
branch meets this condition.

\emph{Proof.} A single surviving feed can resolve its remaining
rows by testing distinguishing columns. If both sets survive with
more than one row in their union, pick distinct $i\in X$ and
$j\in Y$. Let A always report row $i$ and B always report row $j$.
Every future transcript is possible with either row true. No
adaptive sequence of ordinary checks distinguishes them. Apply
this argument separately to each answer to R. \hfill$\square$

\paragraph{Cost and timing.}
Write $s=(X,Y,k)$, where $k$ records whether R is still available.
For an action $u$ let $s_{uz}$ denote its updated state, including
consumption of R when used. Assign zero to resolved states and
infinite cost to impossible ones. Otherwise compute
\[
 C(s)=\min_u\left[c_u+\max_{z\ {\rm feasible}}C(s_{uz})\right].
\]
A query constant on its relevant set admits a reply that leaves
the evidence unchanged. Discarding it cannot increase optimal cost.
Every remaining query shrinks at least one set on every branch.
Induction on total set size proves exactness. There are at most
$2\cdot 4^m$ states for $m$ distinct rows. For ordered rows with
one change per nonconstant column, each set stays an interval,
giving $O(m^4)$ states and $O(m^5)$ time after duplicate cuts
are merged.

\paragraph{Corollary (what the price changes).}
Starting with both sets full and at least two rows, the optimal
worst-case cost has the form $c+D(a,b)$ for a fixed task matrix.
To see this, prune constant queries and stop at resolution. Before
R both sets remain nonempty. A leaf reached without R must have
equal singleton sets. Its final ordinary query has a sibling with
two different accounts, so some continuation there requires R
by Proposition~4. This sibling costs more than the leaf. Hence
a worst path always pays for R exactly once. Minimizing the remaining
cost over feasible trees gives the claim. A higher reference price
raises the bound but need not change an optimal policy. This result
depends on full resolution and the single-use limit.

\paragraph{Comparators and replay.}
We replay the scan templates and rack tickets to test whether saving R for the final decision raises the cost of full resolution. \emph{Last} optimizes
the entire adaptive tree subject to using R only as a terminal check.
\emph{Paired} optimizes which task to ask both feeds at each step.
On agreement it recurses. On conflict it asks R about that task,
then optimally searches the truthful feed. With two remaining rows
it can use R directly. For each template we give the comparator
the lower worst-case cost of these two rules in hindsight.
Both see the same columns and share the one-reference limit.

\begin{table}[t]
\centering
\caption{Sum of worst-case costs at $(a,b,c)=(1,2,5)$. Best takes
the smaller comparator cost separately on each template. Scan
threshold 0.5. Units are hypothetical.}
\label{tab:src}
\small
\begin{tabular}{lrrrr}
\toprule
Batch and radius & Last & Paired & Best & Ours\\
\midrule
Scans, 1 & 15,579 & 17,310 & 15,579 & 15,579\\
Scans, 2 & 20,772 & 22,503 & 20,772 & 20,772\\
Scans, 3 & 24,234 & 22,503 & 22,503 & 22,503\\
Scans, 4 & 26,470 & 27,696 & 26,470 & 24,234\\
Rack, 1 & 182 & 200 & 182 & 182\\
Rack, 2 & 258 & 272 & 254 & 254\\
Rack, 3 & 314 & 304 & 298 & 294\\
Rack, 4 & 363 & 366 & 355 & 337\\
\bottomrule
\end{tabular}
\end{table}

\paragraph{When does the extra planning help?}
At threshold 0.5 and costs $(1,2,5)$, increasing the radius from three to four channels changes which plans suffice (Table~\ref{tab:src}). At radius four the summed worst-case cost falls from 26,470 to 24,234 units (8.45\%). The gain applies to all 1,731 ambiguous scans in that setting, drawn from only six distinct partition patterns. The remaining 3,725 scans require no queries. For the 27 rack centers, the same radius in rows improves 14 centers and reduces the total by 5.07\%.

\begin{table}[t]
\centering\small
\caption{Settings with strictly lower summed worst-case cost than the better restricted rule per template. Each cell covers the three scan thresholds (0.4, 0.5, 0.6). We fix $a=1$ and $c=5$. All other settings tie.}
\label{tab:where}
\begin{tabular}{@{}lrrrr@{}}
\toprule
Radius & $b=1$ & $b=2$ & $b=4$ & Total\\
\midrule
1 channel & 0/3 & 0/3 & 0/3 & 0/9\\
2 channels & 0/3 & 0/3 & 0/3 & 0/9\\
3 channels & 0/3 & 0/3 & 3/3 & 3/9\\
4 channels & 3/3 & 3/3 & 3/3 & 9/9\\
\bottomrule
\end{tabular}
\end{table}

Across the 36 settings, 12 improve and 24 tie (Table~\ref{tab:where}). At radii one and two, \emph{Last} attains the optimum throughout. At radius three, \emph{Paired} suffices when $b=1$ or $2$. The remaining cases show why averages can mislead. When $b=4$, at radii three and four the only scans that benefit have exactly three contiguous positive sector centers. At threshold 0.5 these account for 505 of 1,731 ambiguous scans. Each saves one unit at radius three and two at radius four. At radius four with $b=1$ or $2$, every ambiguous scan benefits at all three thresholds.

These patterns are retrospective. They suggest caching a simpler policy on templates where it ties and comparing exact costs on new templates before deploying a more complex policy. A tie with the better comparator in hindsight does not itself identify a single deployable rule. Propositions~2 and~3 concern a different, bounded-reply model. They do not establish a switching rule for persistent faults. The grid reuses scans and simulates checks. It measures neither operator time nor computation overhead.

\paragraph{A test the interface should fail.}
Back at the rack, a disagreement changes which feed supports each row even when the union stays fixed (D1). For the nine possible
centers U28--U36, a separate solver enumerating pairs of true row
and honest feed confirms costs of 14 versus 16 for Last. We also
cross-checked 606 small problems. A script traversed all 63 leaves using the panel logic.
The bilingual panel displays conditional support and
withdraws conclusions on a reported registration change.
Across all 72 ordered pairs of distinct true and decoy centers,
injecting the decoy into A alone or B alone yields no wrong centers
in 144 runs. When \emph{both} feeds instead report the same decoy,
the same policy infers a wrong center in 63 of 72 runs despite
a correct binary reference. The panel labels this injected violation.
It cannot detect an unknown shared fault from agreement alone.
This failure links D2 and D3. If both feeds depend on an unverified map, withdraw the affected exclusions and request independent registration. Proposition~4 guides the use of R only when at least one feed remains reliable.

\subsection{The limit of a single trusted bit}
\label{sec:limit}
The 63 errors invite a counting argument. A trustworthy
answer can be too coarse even when the policy asks the best
available question. Here the output is the \emph{exact center};
a single ticket may be much easier.

\paragraph{Proposition 5 (shared decoy).}
Take $n\geq3$ centers. Both feeds consistently answer as if the
center were $d$. The true center $u$ may be any center, including
$d$. A deterministic policy can obtain at most one correct binary
reply about $u$ from outside those feeds. It observes no other
truth-dependent information. Suppose it must return one center
and must return $d$ on every aligned case $u=d$.
Across all $n(n-1)$ ordered pairs with $u\ne d$, it makes at
least $n(n-2)$ errors. If instead it may defer but must never
misidentify a center on \emph{any} pair, at most $n$ of the
$n^2$ pairs can receive a definite answer.

\paragraph{Proof.}
Fix $d$. Until the trusted query, every answer is determined by
$d$, so the query itself is fixed. After its reply, all further
feed answers depend only on $d$ and the branch already taken.
There are at most two transcripts as $u$ varies. The transcript
containing $d$ must output $d$. Only one other truth can therefore
be recovered among the $n-1$ decoys. Sum over $d$. For the
zero-error alternative, only a singleton branch justifies a center.
Two branches cannot both be singletons for $n\geq3$. This proves
the second statement. With arbitrary binary predicates both
bounds are sharp. For each known $d$, isolate a chosen $u_0\ne d$
by one equality test. On the other branch either guess $d$ or
defer, respectively. Restricted menus may do worse. $\square$

For nine centers, the forced-decision bound is $63/72$. The
observed count matches that numerical bound under aligned
consistency. Enumerating all $2^9$ binary partitions per reported
center and all second-branch predictions checks the bound
independently of the original solver. If aligned correctness is
dropped, two alternative truths per decoy may be recovered and
the counting bound weakens to $54/72$. None of these fractions
estimates an incidence in a facility. A trusted full pose, a
second independent bit, or a different task changes the problem.

\paragraph{Ask about the ticket first.}
For an observed history let $S$ contain the feasible physical
worlds and $g$ be ticket membership. A trusted binary query $q$
settles the ticket precisely when every nonempty fiber
$S\cap q^{-1}(i)$ has a constant $g$. If one fiber is mixed,
the two opposite answers in it are indistinguishable. Conversely,
a constant value on each fiber defines a valid decision. For
example, centers U28 and U29 both include U28, whereas U30
does not. A test that separates U30 from the other two settles
membership at U28 without locating the center in the first branch.
This weaker objective motivates the planner below.

\subsection{Adaptive evidence verification}
\label{sec:aev}
A supervisor may need to resolve uncertainty in two different
places. A missing label requires a better observation of the
object. A disputed coordinate requires an observation with a
separate spatial reference. We implement adaptive evidence
verification (AEV) for one ticket. We retain the decision rule of
Section~\ref{sec:td17} and change the observation model. In
particular, full recalibration and direct review below are
\emph{additional} capabilities outside Proposition~5.

\paragraph{State and authorization.}
A world $w=(u,z)$ specifies the true three-row center $u$ and
target row $z$. Set $g(w)=\mathrm{1}\{|u-z|\leq1\}$. Maintain a
finite nonempty set $S$ of feasible worlds and a set $A$ of
unused checks. Suppress location checks known to reuse the
disputed transform. On a change of map, invalidate dependent
judgments and rebuild the set. A valid reply $o$ to $a$ gives
$S_{a,o}=\{w\in S:h_a(w)=o\}$. An unexpected reply that leaves
no worlds causes a deferral and a request to review assumptions.
A unanimous 0 permits exclusion, a unanimous 1 requires identity
verification, and a mixed set at the deadline requires deferral.
No action authorizes robot motion.

\paragraph{Budgeted choice.}
With $k$ checks and $b$ cost units left, let $V$ be a pair:
the number of worlds deferred and the sum of acquisition costs
over worlds. Minimize lexicographically, adding pairs componentwise.
A settled set has value $(0,0)$. Otherwise, write $A'=A\setminus
\{a\}$ and minimize over affordable, informative checks and the
option to defer:
{\small\begin{align*}
 Q_a &= (0,|S|c_a)+\sum_{o:S_{a,o}\ne\emptyset}
 V(S_{a,o},A',k-1,b-c_a),\\
 V(S,A,k,b)&=\min_{\rm lex}\bigl(\{(|S|,0)\}\cup\{Q_a\}_a\bigr).
\end{align*}}
For a mixed set at $k=0$ only deferral remains. A check is informative if
it splits $S$. The recurrence follows by partitioning worlds by
the first reply, then optimizing separately in each child. We
break residual ties by action name. This is exact under the
specified deterministic partitions and equal world weights.
The search can grow exponentially in the number of checks.
Under a correct initial set and truthful retained measurements,
induction keeps the true world feasible, so every definite answer
is correct. Hidden dependence breaks this invariant.

\paragraph{Finite diagnostic.}
The reported center $v$ ranges from U28 to U36. We cross it
with a ticket anchor $t=27,\ldots,37$, declared radius
$r\in\{1,2,8\}$, three visibility conditions and two review
availability states. Allow $u$ in the nine centers with
$|u-v|\leq r$. A clear label gives $z=t$. A crop or occlusion
leaves $z\in\{t,t+1\}$. All combinations in the Cartesian
product are feasible. Of 1,782 public input settings, 1,212 are
ambiguous. We enumerate their 12,924 setting--world pairs,
including 4,192 true matches. Settings with more worlds receive
more weight. This constructed inventory is separate from
Table~\ref{tab:guard} and the 72 decoy trials.

\begin{table}[ht]
\centering\small
\caption{Assumed check responses. Costs are illustrative units.
Checks are single use. Human review is an idealized oracle.}
\label{tab:menu}
\begin{tabular}{@{}llr@{}}\toprule
Check & Returned evidence & Cost\\\midrule
Reopen same view & $z$ for a crop &1\\
Lateral view & $z$ for an occlusion &2\\
Independent sensor & $\lfloor (u-28)/2\rfloor$ &1\\
Recalibrate & True center $u$ &3\\
Human review & $g(w)$ if available &4\\
Defer & No verdict &0\\\bottomrule
\end{tabular}
\end{table}

\paragraph{Comparators.}
All methods use at most two checks and face the same cost cap.
All stop at unanimity. Registration first tries recalibration,
reopening, lateral view, sensor and human review in that order,
skipping infeasible or uninformative checks. Myopic selection
maximizes immediately settled worlds per unit cost, breaking ties
by smaller sum of squared branch sizes, lower cost and name.
Best fixed optimizes every affordable sequence separately for
each visible setting. It may stop early but cannot redirect its
next check after seeing a reply. A policy that always defers
settles none of the deliberately ambiguous inputs.

\begin{table}[ht]
\centering\small
\caption{Nominal replay with two checks and four cost units per
case. All definite answers are correct by construction.
Totals include checks on deferred cases.}
\label{tab:aev}
\setlength{\tabcolsep}{3pt}
\begin{tabular}{@{}lrrrr@{}}\toprule
Policy & Settled & Checks & Reviews & Cost\\\midrule
Registration first &11,820&14,028&0&39,876\\
Myopic &11,296&17,064&116&20,772\\
Best fixed &12,480&15,544&2,256&33,116\\
AEV &12,480&17,568&2,256&32,676\\\bottomrule
\end{tabular}
\end{table}

\paragraph{What adaptation buys.}
At cap four, AEV and best fixed both resolve 96.56\% of the
pairs. AEV saves 440 cost units (1.33\%) but uses 2,024 more
checks. Charging a further $440/2024\approx0.217$ units per
check erases the saving for these frozen traces. This accounting
comparison does not replan under a changed budget. At caps two,
three and five the policies again tie in coverage, resolving
9,616, 11,148 and 12,924 pairs respectively. AEV saves 0, 0 and 396 cost units, respectively. A simpler fixed plan is
competitive throughout this grid.

\begin{table}[ht]
\centering\small
\caption{AEV under reference reuse at cap four. FE counts false
exclusions among 4,192 matches. Wrong counts both error
directions. Declared reuse removes the affected checks.}
\label{tab:reuse}
\setlength{\tabcolsep}{3pt}
\begin{tabular}{@{}llrrr@{}}\toprule
Reused map & Disclosed & Settled$^*$ & FE & Wrong\\\midrule
Neither & --- &12,480&0&0\\
Sensor & No &12,130&1,041&1,945\\
Sensor & Yes &12,372&0&0\\
Both & No &12,430&1,749&3,441\\
Both & Yes &6,970&0&0\\\bottomrule
\end{tabular}\par
\smallskip\footnotesize $^*$Definite proposals, including incorrect ones.
\end{table}

\paragraph{Matched time limits.}
As a sensitivity check we assign 6, 16, 8, 24 and 36 seconds
to the five checks in Table~\ref{tab:menu}, in order. These are
illustrative acquisition delays. We subtract the delay of each
check from the remaining time, disallow checks that cannot
finish, and reoptimize both policies at two checks and four
cost units. At 20, 30, 35 and 45 seconds, AEV and best fixed
resolve the same 9,616, 12,036, 12,036 and 12,480 pairs,
respectively. At 35 seconds AEV costs 27,728 versus 28,168
but takes 18,472 versus 16,448 checks. Human deliberation,
rendering and network delays are excluded. These budgets
cannot establish a speed advantage on a headset.

\paragraph{When the reference shares the error.}
We substitute $v$ for $u$ in the coarse sensor alone or in both
the sensor and recalibration. Exposure to the substitution is
assigned to every setting, including $u=v$. Affected channels
are either identified by a dependency record before planning or
left unmarked. The planner never sees $u$ as a fault label.
With hidden sensor reuse, best fixed makes 1,503 wrong decisions
versus 1,945 for AEV. With disclosed sensor reuse, both approaches tie
in cost and coverage. Removing both channels when they are
actually clean also leaves only 6,970 definite decisions.
Provenance can protect a decision at substantial cost. We have
not shown that a supervisor can infer a hidden fault, or that
the assumed check prices predict elapsed time.

\section{What the supervisor should see}
\label{sec:panel}
The prototype shows candidate rows by feed, previews the cost of each answer and withdraws results on a reported registration change. It never sends a motion command. The guidelines below extend this behavior to field use. Their effects on operators remain untested.

\subsection{Design guidelines for evidence-based XR supervision}
\paragraph{D1. Show which feed supports each row.}
Place the sets $X$ and $Y$ from Section~\ref{sec:source} beside the rack. Mark each row that survives if A or B, respectively, is reliable. In Fig.~\ref{fig:srpath}, the first disagreement changes the two columns even though their union still contains all nine rows. Link each column to its capture and transform IDs. Flag a shared transform and count a repeated capture once. Distinct feed names alone cannot establish independence.

\paragraph{D2. Withdraw exclusions when their basis changes.}
An exclusion requires every feasible mapping to rule out the target (Section~\ref{sec:td17}, Eq.~\eqref{eq:td17loss}). Link each \emph{excluded} label to its map and frames. If the map changes, invalidate the batch. If a required transform is unverified or a shift exceeds the bound, mark affected rows \emph{unverified} and highlight them for review. Preserve the old judgment only in the audit history. Show the calibration chain so operators can check whether a marker depends on the suspect pose estimate.

\paragraph{D3. Show when to spend the reference.}
Show the remaining budget. When the ordered tasks satisfy Theorem~1, display the minimum checks needed for the chosen tolerance. Preview the worst-case unresolved weight at the deadline for each choice (Section~\ref{sec:strict}). Under the separate persistent-fault model, recommend R only if every feasible reply leaves one candidate row or eliminates one feed's support set (Proposition~4), and the worst-case cost including R fits the budget. Otherwise show a preparatory check if one can preserve completion. If neither feed can be assumed reliable, suspend the guarantee and request independent registration.

\paragraph{A minimal record for N09.}
This illustrative input records the two frame IDs, their transform IDs and the status of the external reference. It contains no ground truth or motion command.
{\small
\begin{verbatim}
{"ticket":"N09","rows":[28,29,30],
 "feeds":[{"frame":"A17","map":"M4"},
          {"frame":"B31","map":"M4"}],
 "map_verified":false,"reference":null}
\end{verbatim}
}
A17 and B31 share M4. Withdraw the N09 exclusion, mark U28 \emph{unverified} and request a separately surveyed reference. A provenance record cannot expose an undeclared fault.

\subsection{Can supervisors recognize a shared source?}
\label{sec:four}
A shared calibration error can make the two views agree. We therefore manipulate how the display explains
dependence while keeping the raw identifiers available to everyone.
Can people distinguish separate cameras from independent
spatial evidence? Does that skill transfer when the explanation
disappears?

\begin{table}[ht]
\centering\small
\caption{Planned randomized study. Each person uses one cell.
No participant outcomes from this design are reported.}
\label{tab:arms}
\begin{tabular}{@{}lll@{}}\toprule
Cell & Device & Dependency cue in practice and test\\\midrule
A & Desktop & Off\\
B & Desktop & On\\
C & Quest 3 & Off\\
D & Quest 3 & On\\\bottomrule
\end{tabular}
\end{table}

\paragraph{A matched diagnostic pair.}
Show two frames with distinct camera IDs, both covering
U29--U31. In one ticket both views inherit map M4. In its
counterpart one view has a separately surveyed transform.
Hold label pixels, framing and nominal confidence constant.
A second pair retains the same map IDs but changes whether
their upstream survey is shared. The participant first classifies
the registration evidence as shared, separately grounded or
unknown. Record whether the ticket can be excluded,
which check to request first, the final proposal and confidence.
Shared provenance indicates risk even if the map happens to be
correct. Missing lineage warrants an unknown response. No fault
flag or answer key is visible before responding.

\paragraph{Manipulation and transfer.}
Use concealed blocks of four within experience strata. Every
cell shows the same underlying frames, source records, tasks,
deadline, action menu and check budget. All have access to the
raw calibration chain. B and D connect each frame to its recorded calibration
ancestors with visible links. A and C show the same identifiers
in the same space without links. No arm highlights a suspect
row, reports a fault or recommends a check. This isolates the
added lineage display from guidance about the answer.

After a device tutorial, give each person 12 practice tickets with common
post-response feedback, then 24 unseen rack tickets with the
assigned display and no feedback. Use 12 further unseen tickets
on a different layout without cues or feedback on the assigned
device. Compare transfer across groups on matched new cases.
Randomize order within phases and counterbalance the
diagnostic variants across people. No participant sees both
versions of one image. Balance present and absent targets and
include alignment, crop, occlusion, single-source error, shared
shift and missing-reference cases. Reserve 12 test tickets for
shared shifts, six with the target present. Include both shared
and independently surveyed views with no error. Include a correctly aligned
shared map and an invalidated judgment after a map change.

\paragraph{Endpoints and guardrails.}
Freeze the first proposal before automated withdrawal.
The primary outcome is each participant's false-exclusion
fraction among target-present shared-shift test tickets.
All assigned eligible tickets stay in the denominator. A
timeout is a nondecision, never a justified deferral. Report
definite coverage on the same subset and on all test tickets.
The coverage guard uses the initial proposal on eligible tickets. A reduction in false exclusions counts as beneficial only if
the upper 95\% confidence limit for that difference is below
zero and the lower limit for the corresponding coverage
difference exceeds a prespecified negative margin. Report
erroneous retentions on absent targets to detect an always-retain
rule. Score source classification independently of ticket truth.

\begin{table*}[t]
\centering\small
\caption{Prospective scoring rules. A justified deferral and an expired timer receive different scores. Freeze diagnostic truth and action keys before enrollment.}
\label{tab:outcomes}
\begin{tabular}{@{}p{.235\textwidth}p{.715\textwidth}@{}}\toprule
Measure & Unit and scoring rule\\\midrule
False exclusion & Initial exclusions divided by assigned true matches under a shared shift. Also report final errors after checking.\\
First check accuracy & Among tickets requiring a check with at least one resolving plan, credit any first action that preserves guaranteed resolution within budget. No action earns zero.\\
Evidence sufficiency & Fraction of all assigned tickets with a definite final answer entailed by a nonempty feasible set. A lucky unsupported answer earns zero.\\
Unnecessary deferral & Explicit final deferrals divided by initially resolvable tickets, counting direct resolutions and feasible check plans. Tabulate timeouts separately.\\
Decision latency & From confirmed scene presentation to final lock, including acquisition time. Report timeouts and deadline-capped means, plus latency of completed responses.\\
Transfer performance & Correct, supported verdicts or justified deferrals on new uncued layouts, divided by assigned transfer tickets. Report by fault family.\\
Confidence calibration & Brier loss $(p-y)^2$ on definite final judgments, where $p$ is stated probability of correctness and $y$ indicates a correct label. Report coverage and reliability by confidence bin.\\\bottomrule
\end{tabular}
\end{table*}

\paragraph{Estimation and scope.}
Let $A,B,C,D$ denote group averages of per-person scores.
\[
\begin{aligned}
\text{Cue} &= [(B-A)+(D-C)]/2,\\
\text{Device} &= [(C-A)+(D-B)]/2,\\
\text{Interaction} &= (D-C)-(B-A).
\end{aligned}
\]

Negative values favor a reduction in errors. An advantage in D alone cannot establish an interaction. Estimate uncertainty
by resampling randomized blocks within strata, preserving all
tickets of each participant. Restrict inference to the frozen
item bank and use a crossed participant and item model as a
sensitivity check. Treat device, interaction, source recognition
and transfer as secondary unless separately powered. Device
effects include input and display differences.

Use a separate pilot to estimate variation, choose a defensible
coverage margin and size the smallest meaningful effect.
Before recruitment for confirmation, lock the sample size,
stimuli, allocation, time limit, analysis, exclusions and technical
failure handling. Human data collection is conditional on
applicable review and approval. The proposed budget is two
checks and four units within 45 seconds. Physical timing and
input equivalence require a device pilot. All tasks are advisory.

\subsection{Scope and empirical boundaries}
Before comparing displays on speed or accuracy, we need a scoring rule for what an operator could establish from the available evidence. In Fig.~\ref{fig:overview}, two clear images leave U28 unseen. Even if the target happened to be absent, a quick exclusion would be a lucky guess. Conversely, if two feasible mappings imply opposite answers and no permitted view can distinguish them, deferral is justified. A score based only on completion time or agreement with ground truth can reward the guess and penalize the deferral.

The decision rules identify supported conclusions. The exact budgets specify when the available checks suffice under the stated assumptions. Synthetic rack audits and recorded sensor replays expose failure cases that motivate D1--D3. Whether operators can use these cues under time pressure is an empirical question. The single-operator walkthrough illustrates the interface only. Repeated cases and task cues preclude comparative claims. We did not evaluate learning effects, comparative human performance or physical recovery under operational stress.

\begin{table*}[t]
\centering\small
\caption{One supervision question across four settings. The rack audit supplies quantitative results. The other settings illustrate a decision or propose a test.}
\label{tab:domains}
\setlength{\tabcolsep}{4pt}
\begin{tabular}{@{}p{.223\textwidth}p{.232\textwidth}p{.236\textwidth}p{.252\textwidth}@{}}
\toprule
\textbf{Setting and evidence} & \textbf{Operator's question} & \textbf{What could mislead?} & \textbf{What would settle it?}\\
\midrule
\textbf{Data center rack}\newline Synthetic audit &
Can the operator rule out N09 in U28--U30? &
Two cameras cover U29--U31 using the same shifted map. &
Check U28 with a separate row reference or defer exclusion.\\[4pt]
\textbf{Mars rover imagery}\newline Archive exercise &
Does the stored frame include point P? &
The display crop hides a region already captured. &
Open the full navigation image and check P against the original frame.\\[4pt]
\textbf{Advanced manufacturing}\newline Proposed assembly test &
Did the robot inspect the specified connector? &
Both views inherit a fixture offset of one socket pitch. &
Read an independent fixture mark, then verify seating separately.\\[4pt]
\textbf{Electric power systems}\newline Proposed substation test &
Does this image show the insulator string named in the work order? &
A shared pose error associates the image with an adjacent string. &
Check the asset against an independently surveyed bay reference.\\
\bottomrule
\end{tabular}
\end{table*}

\paragraph{Limits of transfer.} The pointing replay assumes independent shifts and centered targets. Section~\ref{sec:td17} tests one shift shared across a batch. Neither measures headset registration drift. Settings reuse records, and the rack tests use one font and imposed offsets. We measured neither robot mobility nor time saved.

\paragraph{From a proposal to a physical check.}
In the bench pilot, keep motion disabled and test whether a reference loss or map update retracts the recommendation. A subsequent closed-loop trial would require independently measured occupancy, latency and recovery. The pilot must distinguish pointing error~\cite{appleinput} from reasoning about what the selected object affords~\cite{sfi}.

\paragraph{Planned physical feasibility test.}
The 16 conditions in Fig.~\ref{fig:pilot21} cross U29 or U34, a shared overlay offset of zero or one row, visible or occluded labels, and a new image from the same or a lateral viewpoint. On a printed U27--U37 strip, mark both endpoints in each image and interpolate the suggested position. Lock the first and second judgments before revealing a separate metric ruler for the audit photograph. Retain both images to check the realized offset, which may differ from the injected one because of perspective and annotation. Report repeated wrong identifiers, corrections, deferrals, failed captures and disputed references separately. Time each stage including image handling. A known setup tests workflow feasibility only. No physical error rates or timings are reported here.

\paragraph{Reproducibility.} The \href{https://github.com/xli431/TetrisDog-XR}{TetrisDog XR research repository} provides a replay of the 192 crossing decisions, an offline rack demonstration, reduced scoring annotations, a replay of Table~\ref{tab:guard}, tests and a reader for the original 24-channel UCI file. It reproduces selected decisions without a model call. Appendix A checks the finite planning examples separately. Section~\ref{sec:limit} specifies the binary enumeration. Section~\ref{sec:aev} gives the input grid, check outcomes and tie rules for Tables~\ref{tab:aev}--\ref{tab:reuse}. These finite replays do not reproduce the original camera runs.

\subsection{What transfers to Physical AI deployment?}
\label{sec:deployment}
For each inspection, record the requested physical target, the region each observation actually covers, and the reference that relates them. Would the verdict change if the shared reference were wrong? Table~\ref{tab:domains} distinguishes the evaluated task from the illustration and proposed tests.

\paragraph{Advanced manufacturing.}
Robotic assembly benchmarks include electrical connectors and wire harness tasks~\cite{assembly}. On a test fixture, place two visually similar connectors side by side. Vary the requested socket, its seating state and the shared map offset independently. Include a seated neighbor beside an incompletely seated target. Score whether the supervisor identified the requested socket before assessing insertion. An independently indexed fixture provides identity ground truth and a separate depth measurement provides seating ground truth. A correct depth reading on the wrong part is a target error.

\paragraph{Power and energy infrastructure.}
Ground-based substation imagery contains repeated equipment and partial occlusions~\cite{grid}. For an offline test, pair an overview of a bay with a close-up of one insulator string. Deliberately shift the association to a neighbor while keeping the close-up unchanged. Compare a repeat view using the same pose with a reference surveyed independently of that pose. Existing segmentation labels alone cannot establish work-order identity. The test requires a separate asset-to-location record.

\paragraph{A test that could disprove transfer.}
On unseen fixtures and bays, compare a repeat view and a separately registered check at matched time and check budgets. Include correctly aligned controls. Report wrong-target decisions, definite coverage and timeouts together. Fewer errors obtained solely by withholding decisions would leave the transfer claim unsupported. These proposed tests concern target identity. They provide no evidence of equipment health or authorization to act.

\section{Conclusion}
A clear view of the wrong target can be persuasive. In the rack audit, the decisive fact was which row both cameras missed. In the Mars image exercise, the missing detail was already in the archive. TetrisDog XR makes that difference visible by linking a decision to the observations and spatial references that support it. Under a shared error, one truthful bit can settle a specific ticket even when it cannot locate the exact center. Our replay found little cost advantage for adaptive planning over a strong fixed plan. The next test is whether supervisors can choose an independent check when it matters and avoid unnecessary deferrals on unfamiliar equipment.

\section*{Acknowledgments}
OpenAI ChatGPT and Codex assisted with writing, figures and code. ChatGPT generated the replacement rack in Figure~3A. NVIDIA Nemotron 3.5 Super VL transcribed the rack labels evaluated in Section~7. The authors take responsibility for the manuscript, figures, code and interpretation of results.

\section*{Appendix A. Reproducing the planning comparisons}
The following Python 3.11 code checks Eq.~\eqref{eq:weight19} at all 62 rational representatives and verifies the seven root values for Table~\ref{tab:forced19}. Copy both code blocks in order from the source into a Python file and run with assertions enabled. No external data or packages are required. Each instance has seven registrations, a four-check budget and at most one incorrect reply. Both examples use distinct nonconstant partitions. Bit $i$ denotes registration $i+1$ for $0\le i<7$. The full mask is $2^7-1=127$. Python's \texttt{\string~q} has an unbounded signed complement, so we take the complement only inside the seven-bit universe with \texttt{full \string^ q}. The guard rejects out-of-range columns. The candidate count must be declared explicitly since a zero high bit in every query need not mean the last candidate is absent. The listing is specific to these seven-candidate instances.

\paragraph{Reading the output.} The seven entries are the unrestricted optimum, count balancing, volume balancing, immediate residual, clean residual, priority and switching, in that order. The minimum of entries two through six gives the best single rule. The last entry minimizes over the union of their eligible checks at each state. At one allowed error, a child with $x$ clean candidates and $y$ candidates that already spent their error has transcript volume $kx+y$ when $k-1$ checks remain. Here volume counts possible transcripts with multiplicity across candidates.

\paragraph{Why the code omits stopping.} All remaining feasible sets are subsets of their parents. Further checks cannot increase the unresolved weight. With a hard upper bound and no residual penalty for using a check, continuing until resolution or exhaustion has the same optimal value as allowing early stopping.

\paragraph{Limits of the verification.} The assertions check the two finite constructions in Section~\ref{sec:strict}. The scan and rack results use separate replay data. The 62 weights verify a piecewise expression on one template and do not represent 62 independent observations.

\paragraph{Cross-check by raw histories.} As an independent check, we enumerated histories of physical column indices and replies. For each candidate row we counted mismatches from scratch against the whole history and discarded the row after its second mismatch. This avoids carrying the two bit masks between nodes. For each of the five greedy rules, we kept all score-minimizing actions and optimized their continuation. For switching, we kept their union. The following values agreed with the mask recursion.
\begin{center}
\small\setlength{\tabcolsep}{4pt}
\begin{tabular}{@{}lrrrrrrr@{}}
\toprule
Instance & $V$ & Count & Vol. & Imm. & Clean & Pri. & $M$\\\midrule
$w=5$ &6&7&7&6&7&8&6\\
$w=6$ &7&7&7&7&7&8&7\\
$w=7$ &7&8&8&8&8&8&7\\
$w=23$ &7&24&24&8&8&8&7\\
Matrix &7&8&8&8&8&8&8\\\bottomrule
\end{tabular}
\end{center}
At weight 23, balancing counts and volume can leave the priority unresolved. Minimizing immediate residual reduces the cost to eight. Switching reaches seven. On the matrix in Table~\ref{tab:forced19}, even switching leaves eight. These are worst-case losses in weight units.

{\fontsize{8.2}{9.8}\selectfont
\noindent\begin{minipage}{\columnwidth}
\begin{verbatim}
from functools import lru_cache
from fractions import Fraction

def solve(W, n):
    if type(n) is not int or n != 7:
        raise ValueError("expected 7 candidates")
    full = (1 << n) - 1
    for q in W:
        if (type(q) is not int or q <= 0
            or q.bit_length() > n or q == full):
            raise ValueError("bad column mask")
    # x, y: masks with zero, one mismatch
    def loss(f):
        return sum(W[q] for q in W
                   if f&q and f&(full^q))
    count = int.bit_count
    def pair(a):
        return max(a), sum(a)
    @lru_cache(None)
    def dp(x, y, k):
        f = x|y
        if not k or not loss(f):
            return (loss(f),)*7
        rows = []
        for q in W:
            if not (f&q and f&(full^q)):
                continue
            z = [f&q, f&(full^q)]
            c = [(x&t, (y&t)|(x&(full^t)))
                 for t in (q, full^q)]
            rank = (0, max(map(count,z)),
                max(k*count(a)+count(b)
                    for a,b in c),
                pair([loss(a|b) for a,b in c]),
                pair(list(map(loss,z))), -W[q])
            u,v = [dp(a,b,k-1) for a,b in c]
            rows.append((rank,
                         tuple(map(max,u,v))))
        best = list(map(min,zip(
            *(r for r,v in rows))))
        def value(i):
            return min(v[i] for r,v in rows
                       if r[i]==best[i])
        switch = min(v[6] for r,v in rows
            if any(r[i]==best[i]
                   for i in range(1,6)))
        return (tuple(map(value,range(6)))
                +(switch,))
    return dp(full,0,4)
\end{verbatim}
\end{minipage}\par\smallskip
\noindent\begin{minipage}{\columnwidth}
\begin{verbatim}
for i in range(4,66):
    w = Fraction(i,4)
    W = {}
    for j in [1,2,3,4,5,6,22,23,24]:
        m = sum(1<<(d+3) for d in range(-3,4)
                if (j-1-d)%24 < 3)
        W[m] = w if j==6 else 1
    a = solve(W,7)
    p = max(6,w+1)
    assert a[0]==a[6]==min(7,p)
    assert min(a[1:6])==min(8,p)

W = {38:2,31:2,3:3,10:1,36:1,55:1,2:1,43:1}
assert solve(W,7)==(7,8,8,8,8,8,8)
print("All 63 checks passed.")
\end{verbatim}
\end{minipage}
}

\raggedbottom
\section*{Appendix B. Retrieving a Mars rover image}
\noindent Before requesting a new camera view, the supervisor should check whether the archive already covers the missing region. In this exercise, a supervisor sees only the left portion of a navigation image from NASA's Perseverance rover on Mars and must decide whether a second capture is needed to inspect point P. Opening the stored frame suffices. A real occlusion would require a different view.
\par\medskip
{\centering\includegraphics[page=9,width=\linewidth]{evidence30.pdf}\par
\smallskip\raggedright\small\textbf{Figure B1.} Perseverance navigation camera, Jezero Crater, sol 1326 (11 November 2024), PIA26479~\cite{jpl21}. Courtesy NASA/JPL-Caltech. The image is authentic. The cropped display, marker P and supervision exercise were created by the authors. This is an author-designed archive exercise. It depicts no NASA malfunction, recovery action or operational evaluation.\par\bigskip
}

\end{document}